\documentclass[aps,prl,twocolumn,superscriptaddress,nofootinbib]{revtex4-2}

\usepackage{amsmath,amssymb,amsthm}
\usepackage{graphicx}
\usepackage{float}
\usepackage{longtable}
\usepackage{tikz}
\usetikzlibrary{arrows.meta,calc,decorations.markings}
\usepackage[colorlinks=true,allcolors=blue]{hyperref}

\definecolor{Xc}{RGB}{212,17,89}      
\definecolor{Zc}{RGB}{26,133,255}     
\definecolor{Gc}{RGB}{60,160,90}
\definecolor{Oc}{RGB}{235,150,40}
\tikzset{
  latt/.style      = {gray!55, line width=0.3pt},
  dq/.style        = {circle, fill=black, draw=none, inner sep=0pt, minimum size=1.8pt},
  xop/.style       = {Xc, line width=1.8pt, opacity=0.85, line cap=round},
  zop/.style       = {Zc, line width=1.8pt, opacity=0.85, line cap=round},
  xopf/.style      = {Xc!40, line width=1.8pt, line cap=round},
  xopd/.style      = {Xc, line width=1.8pt, opacity=0.9, line cap=round, dash pattern=on 1.6pt off 1.9pt},
  anyon/.style     = {rectangle, fill=Zc, draw=Zc!55!black, inner sep=0pt, minimum size=4.4pt, line width=0.4pt},
  anyonh/.style    = {circle, fill=Zc, fill opacity=0.16, draw=none, inner sep=0pt, minimum size=10pt},
  anyonx/.style    = {rectangle, fill=white, draw=Zc!80!black, inner sep=0pt, minimum size=4.4pt, line width=0.5pt},
  xchk/.style      = {rectangle, fill=Xc, draw=Xc!55!black, inner sep=0pt, minimum size=4.4pt, line width=0.4pt},
  anch/.style      = {circle, draw=black, fill=white, inner sep=0pt, minimum size=4.6pt, line width=0.7pt},
  cutl/.style      = {black!85, line width=0.8pt, dash pattern=on 3pt off 2pt},
  strg/.style      = {Xc, line width=2.4pt, opacity=0.55, line cap=round, line join=round},
  arw/.style       = {-{Stealth[length=2mm]}, black!70, line width=0.7pt},
  shiftarw/.style  = {-{Stealth[length=1.4mm]}, black!55, line width=0.4pt},
  lbl/.style       = {font=\scriptsize},
  box/.style       = {draw=black!70, line width=0.5pt},
  bar/.style       = {line width=1.8pt, line cap=round},
}
\newcommand{\anyonat}[1]{\node[anyonh] at #1 {};\node[anyon] at #1 {};}

\newcommand{\F}{\mathbb{F}_2}
\tikzset{pbcup/.style={decorate, decoration={markings, mark=at position #1 with {\arrow[black!70, solid]{Stealth[length=1.4mm]}}}},
         pbcright/.style={decorate, decoration={markings, mark=at position #1 with {\arrow[black!70, solid]{Stealth[length=1.4mm] Stealth[length=1.4mm]}}}}}
\newcommand{\pbcsides}[5]{\path[pbcup=#5] (#1,#2) -- (#1,#4); \path[pbcup=#5] (#3,#2) -- (#3,#4);}
\newcommand{\pbcbox}[6]{\pbcsides{#1}{#2}{#3}{#4}{#5}\path[pbcright=#6] (#1,#2) -- (#3,#2); \path[pbcright=#6] (#1,#4) -- (#3,#4);}
\newtheorem{lemma}{Lemma}

\newcommand{\tilebox}[1]{%
  \foreach \i in {0,...,#1} \draw[latt] (\i,-0.4) -- (\i,#1.4);
  \foreach \j in {0,...,#1} \draw[latt] (-0.4,\j) -- (#1.4,\j);
  \pgfmathtruncatemacro{\bm}{#1-1}
  \foreach \i in {0,...,\bm} \foreach \j in {0,...,#1} \node[dq] at (\i+0.5,\j) {};
  \foreach \i in {0,...,#1} \foreach \j in {0,...,\bm} \node[dq] at (\i,\j+0.5) {};
  \draw[box] (0,0) rectangle (#1,#1);}
\newcommand{\tileanch}{\node[anch] at (0,0) {};}
\tikzset{tilepic/.style={scale=#1,baseline={([yshift=-0.6ex]current bounding box.center)}}}

\newcommand{\tcgrid}[1]{%
  \pgfmathtruncatemacro{\bm}{#1-1}
  \foreach \i in {0,...,\bm} \draw[gray, thick] (\i,0) -- (\i,#1);
  \foreach \j in {0,...,\bm} \draw[gray, thick] (0,\j) -- (#1,\j);}
\tikzset{tcx/.style={Xc, line width=2pt}, tcz/.style={Zc, line width=2pt}}
\newcommand{\exXtc}{\begin{tikzpicture}[scale=0.5, baseline=(current bounding box.center)]\tcgrid{3}
  \draw[tcx] (1,0)--(2,0); \draw[tcx] (0,2)--(1,2); \draw[tcx] (2,1)--(3,1);
  \draw[tcx] (0,0)--(0,1); \draw[tcx] (1,2)--(1,3); \draw[tcx] (2,1)--(2,2);
  \draw[Xc, fill=Xc] (0,0) circle (0.15);\end{tikzpicture}}
\newcommand{\exZtc}{\begin{tikzpicture}[scale=0.5, baseline=(current bounding box.center)]\tcgrid{3}
  \draw[tcz] (0,1)--(1,1); \draw[tcz] (1,0)--(2,0); \draw[tcz] (2,2)--(3,2);
  \draw[tcz] (0,1)--(0,2); \draw[tcz] (1,2)--(1,3); \draw[tcz] (2,0)--(2,1);
  \draw[Zc, fill=Zc] (0,0) circle (0.15);\end{tikzpicture}}
\newcommand{\grossXtc}{\begin{tikzpicture}[scale=0.5, baseline=(current bounding box.center)]\tcgrid{4}
  \draw[tcx] (3,0)--(4,0); \draw[tcx] (0,1)--(1,1); \draw[tcx] (0,2)--(1,2);
  \draw[tcx] (0,3)--(0,4); \draw[tcx] (1,0)--(1,1); \draw[tcx] (2,0)--(2,1);
  \draw[Xc, fill=Xc] (0,0) circle (0.15);\end{tikzpicture}}
\newcommand{\grossZtc}{\begin{tikzpicture}[scale=0.5, baseline=(current bounding box.center)]\tcgrid{4}
  \draw[tcz] (3,0)--(4,0); \draw[tcz] (2,3)--(3,3); \draw[tcz] (1,3)--(2,3);
  \draw[tcz] (0,3)--(0,4); \draw[tcz] (3,2)--(3,3); \draw[tcz] (3,1)--(3,2);
  \draw[Zc, fill=Zc] (0,0) circle (0.15);\end{tikzpicture}}
\newcommand{\exXlabtc}{\begin{tikzpicture}[scale=0.65, baseline=(current bounding box.center)]\tcgrid{3}
  \draw[tcx] (1,0)--(2,0); \draw[tcx] (0,2)--(1,2); \draw[tcx] (2,1)--(3,1);
  \draw[tcx] (0,0)--(0,1); \draw[tcx] (1,2)--(1,3); \draw[tcx] (2,1)--(2,2);
  \draw[Xc, fill=Xc] (0,0) circle (0.15);
  \begin{scope}[every node/.style={font=\tiny,inner sep=0.4pt,outer sep=1.4pt,fill=white,text=Xc}]
  \node[anchor=north] at (1.5,0) {$x$};
  \node[anchor=south] at (0.5,2) {$y^2$};
  \node[anchor=north] at (2.5,1) {$x^2y$};
  \node[anchor=east] at (0,0.5) {$1$};
  \node[anchor=west] at (1,2.5) {$xy^2$};
  \node[anchor=west] at (2,1.5) {$x^2y$};
  \end{scope}\end{tikzpicture}}
\newcommand{\exZlabtc}{\begin{tikzpicture}[scale=0.65, baseline=(current bounding box.center)]\tcgrid{3}
  \draw[tcz] (0,1)--(1,1); \draw[tcz] (1,0)--(2,0); \draw[tcz] (2,2)--(3,2);
  \draw[tcz] (0,1)--(0,2); \draw[tcz] (1,2)--(1,3); \draw[tcz] (2,0)--(2,1);
  \draw[Zc, fill=Zc] (0,0) circle (0.15);
  \begin{scope}[every node/.style={font=\tiny,inner sep=0.4pt,outer sep=1.4pt,fill=white,text=Zc}]
  \node[anchor=north] at (0.5,1) {$x^{-2}y^{-1}$};
  \node[anchor=north] at (1.5,0) {$x^{-1}y^{-2}$};
  \node[anchor=south] at (2.5,2) {$1$};
  \node[anchor=east] at (0,1.5) {$x^{-2}y^{-1}$};
  \node[anchor=east] at (1,2.5) {$x^{-1}$};
  \node[anchor=west] at (2,0.5) {$y^{-2}$};
  \end{scope}\end{tikzpicture}}

\newcommand{\cBXtc}{\begin{tikzpicture}[scale=0.5, baseline=(current bounding box.center)]\tcgrid{3}
  \draw[tcx] (0,0)--(1,0); \draw[tcx] (1,0)--(2,0); \draw[tcx] (0,1)--(1,1);
  \draw[tcx] (1,0)--(1,1); \draw[tcx] (0,1)--(0,2); \draw[tcx] (2,2)--(2,3);
  \draw[Xc, fill=Xc] (0,0) circle (0.15);\end{tikzpicture}}
\newcommand{\cBZtc}{\begin{tikzpicture}[scale=0.5, baseline=(current bounding box.center)]\tcgrid{3}
  \draw[tcz] (1,2)--(2,2); \draw[tcz] (2,1)--(3,1); \draw[tcz] (0,0)--(1,0);
  \draw[tcz] (2,2)--(2,3); \draw[tcz] (1,2)--(1,3); \draw[tcz] (2,1)--(2,2);
  \draw[Zc, fill=Zc] (0,0) circle (0.15);\end{tikzpicture}}

\tikzset{zopf/.style={Zc!35, line width=1.6pt, line cap=round}}
\newcommand{\inflat}[4]{
  \foreach \i in {#1,...,#2} \draw[latt] (\i,#3-0.5) -- (\i,#4+0.5);
  \foreach \j in {#3,...,#4} \draw[latt] (#1-0.5,\j) -- (#2+0.5,\j);}

\newcommand{\anyonpic}{\begin{tikzpicture}[tilepic=0.28]\inflat{-1}{3}{-2}{4}
  \anyonat{(0,0)}\anyonat{(2,1)}\anyonat{(0,2)}\end{tikzpicture}}
\newcommand{\Pstring}{\foreach \i in {2,4,6} \draw[xop] (0,\i)--(0,\i+1);
  \foreach \i in {0,2,4} \draw[xop] (0,\i)--(1,\i);}
\newcommand{\Ppic}{\begin{tikzpicture}[tilepic=0.28]\inflat{-3}{2}{-3}{7}\Pstring\end{tikzpicture}}
\newcommand{\epsPpic}{\begin{tikzpicture}[tilepic=0.28]\inflat{-3}{2}{-3}{7}
  \anyonat{(-2,-2)}\anyonat{(0,-1)}\anyonat{(-2,0)}\anyonat{(-2,4)}\anyonat{(0,5)}\anyonat{(-2,6)}\Pstring\end{tikzpicture}}

\newcommand{\macroPpic}{\begin{tikzpicture}[scale=0.8, baseline={([yshift=-0.6ex]current bounding box.center)}]
  \draw[Xc, line width=0.9pt] (0.27,0.25) -- (0.27,1.35);
  \draw[Xc, line width=0.9pt] (-0.27,0.25) -- (-0.27,1.35);
  \node[text=Xc] at (0,0.8) {$P$};
  \node[circle, draw=Zc, line width=0.9pt, fill=white, minimum size=0.6cm, inner sep=0pt] at (0,0) {$a_1$};
  \node[circle, draw=Zc, line width=0.9pt, fill=white, minimum size=0.6cm, inner sep=0pt] at (0,1.6) {$a_2$};
  \end{tikzpicture}}

\newcommand{\toruspic}[1]{\begin{tikzpicture}[baseline={([yshift=-0.6ex]current bounding box.center)},
    any/.style={circle, draw=Zc, line width=0.8pt, fill=white, minimum size=0.42cm, inner sep=0pt, font=\scriptsize}]
  \draw[black!70, line width=0.5pt] (0,0) rectangle (2,3);
  \draw[-{Stealth[length=1.6mm]}, black!70] (0,1.35) -- (0,1.65);
  \draw[-{Stealth[length=1.6mm]}, black!70] (2,1.35) -- (2,1.65);
  \draw[-{Stealth[length=1.6mm] Stealth[length=1.6mm]}, black!70] (0.35,0) -- (0.65,0);
  \draw[-{Stealth[length=1.6mm] Stealth[length=1.6mm]}, black!70] (0.35,3) -- (0.65,3);
  #1\end{tikzpicture}}
\newcommand{\band}[3]{
  \draw[Xc, line width=0.7pt] (#3+0.09,#1) -- (#3+0.09,#2); \draw[Xc, line width=0.7pt] (#3-0.09,#1) -- (#3-0.09,#2);}
\newcommand{\toruscancel}{\toruspic{\band{0.8}{3}{1}\band{0}{0.8}{1}
  \node[any, dashed] at (1,0.8) {};
  \node[font=\scriptsize, text=Zc, anchor=west] at (1.25,0.8) {$a_1=a_2$};}}
\newcommand{\torusnocancel}{\toruspic{\band{1.85}{3}{1}\band{0}{1.15}{1}
  \node[any] at (1,1.85) {$a_1$}; \node[any] at (1,1.15) {$a_2$};}}

\tikzset{idarr/.style={-{Stealth[length=1.4mm]}, black!70},
         idarrr/.style={-{Stealth[length=1.4mm] Stealth[length=1.4mm]}, black!70},
         anyc/.style={circle, draw=Zc, line width=0.8pt, fill=white, minimum size=0.32cm, inner sep=0pt}}
\newcommand{\vband}[3]{
  \draw[Xc, line width=0.7pt] (#1-0.08,#2) -- (#1-0.08,#3); \draw[Xc, line width=0.7pt] (#1+0.08,#2) -- (#1+0.08,#3);}
\newcommand{\smalltorus}[1]{\begin{tikzpicture}[scale=0.75,baseline={([yshift=-0.6ex]current bounding box.center)}]
  \draw[black!70, line width=0.5pt] (0,0) rectangle (2,2);
  \draw[idarr] (0,0.85) -- (0,1.15); \draw[idarr] (2,0.85) -- (2,1.15);
  \draw[idarrr] (0.35,0) -- (0.6,0); \draw[idarrr] (0.35,2) -- (0.6,2);
  \vband{1.2}{0}{2}#1\end{tikzpicture}}
\newcommand{\fluxcut}{\begin{tikzpicture}[scale=0.75,baseline={([yshift=-0.6ex]current bounding box.center)}]
  \draw[black!70, line width=0.5pt] (0,0) rectangle (2,0.9);
  \draw[black!70, line width=0.5pt] (0,1.4) rectangle (2,2.3);
  \draw[idarr] (0,0.3) -- (0,0.6); \draw[idarr] (2,0.3) -- (2,0.6);
  \draw[idarr] (0,1.7) -- (0,2.0); \draw[idarr] (2,1.7) -- (2,2.0);
  \draw[idarrr] (0.35,0) -- (0.6,0); \draw[idarrr] (0.35,2.3) -- (0.6,2.3);
  \vband{1.2}{0}{0.9}\vband{1.2}{1.4}{2.3}
  \node[anyc] at (1.2,0.9) {}; \node[anyc] at (1.2,1.4) {};\end{tikzpicture}}

\newcommand{\bfgraph}[8]{\begin{tikzpicture}[baseline={([yshift=-0.6ex]current bounding box.center)}, >={Stealth[length=1.6mm]},
      v/.style={circle, draw=Zc!70!black, fill=Zc!8, minimum size=0.6cm, inner sep=0pt, font=\scriptsize},
      e/.style={->, black!70, line width=0.5pt}, every node/.style={font=\scriptsize}]
    \node[v] (a) at (0,0) {$a$}; \node[v] (b) at (1.8,0) {$b$}; \node[v] (c) at (3.6,0) {$c$}; \node[v] (d) at (1.8,-1.5) {$d$};
    \draw[e] (a) -- node[above]{$#1$} (b);
    \draw[e] (b) to[bend left=20] node[above]{$#2$} (c);
    \draw[e] (c) to[bend left=20] node[below]{$#3$} (b);
    \draw[e] (c) to[bend right=40] node[above]{$#4$} (a);
    \draw[e] (b) -- node[right]{$#5$} (d);
    \draw[e] (d) -- node[below left]{$#6$} (a);
    \draw[e] (d) -- node[below right]{$#7$} (c);
    #8\end{tikzpicture}}

\begin{document}

\title{Exact distances of bivariate bicycle codes on large tori}

\author{Vincent Steffan}
\email{vincent.steffan@iqm.tech}
\author{Shin Ho Choe}
\email{shinho.choe@iqm.tech}
\affiliation{IQM Germany}

\begin{abstract}
Bivariate bicycle (BB) codes are a popular family of quantum low-density parity-check (qLDPC) codes. They are translationally invariant CSS codes on a
two-dimensional lattice with periodic boundary conditions. The logical dimension of a BB code depends on the shape of the stabilizers and the size of the torus. For many stabilizer shapes, the maximal possible logical dimension (with this stabilizer shape) is already
reached on relatively small lattices of size $\ell_*\times m_*$.  For such codes, we present a
method to formally calculate the distance of the codes on lattices of size $r\ell_*\times rm_*$
for any $r\in\mathbb{Z}_{>0}$ by understanding logical operators on large lattices from anyon theory on small lattices.  In particular, we prove
that the well-known gross code stabilizers on a $12r\times12r$ torus give rise to a code with parameters
$[[288r^2,16,12r]]$.
\end{abstract}

\maketitle

Bivariate bicycle (BB) codes~\cite{bravyi2024high,kovalev2013quantum} are a popular family of quantum low-density
parity-check (qLDPC) codes.  A large amount of work has been done to estimate their
performance under circuit-level noise~\cite{bravyi2024high,wang2024coprime,voss2024multivariate,liang2025generalized} and to
implement logical gates and protocols on them~\cite{bravyi2024high,eberhardt2024logical,sayginel2025fault,cross2024improved,williamson2024low,swaroop2024universal,ide2025fault,cowtan2025parallel,yoder2025tour}.

BB codes are extremely structured.  We use the language of~\cite{haah2013commuting,haah2016algebraic} to describe
them.  A BB code has its qubits on the edges of a square lattice with periodic boundary conditions, i.e., on a torus.
BB codes are CSS codes, and with each vertex we associate one $X$-type and one $Z$-type stabilizer generator.  One
example of stabilizer generators is
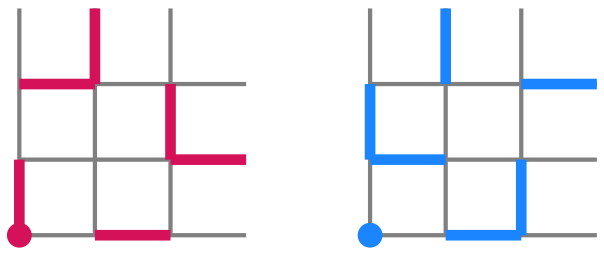
\begin{equation}\label{eq:ex-tiles}
  \exXtc\qquad\exZtc
\end{equation}
We call these ``stabilizer tiles''; the stabilizer generators of a BB code are all translations of these. We will always draw the stabilizer tiles in boxes of size $B\times B$ where $B$ is the minimal possible such number. Here, $B = 3$. We mark the support of a Pauli $X$ operator by highlighting edges in red, and that of a Pauli $Z$ operator by highlighting edges in blue. For these two stabilizer tiles, one can verify that they have even overlap (and with that, commute) in any relative position on the lattice.
The most well-known BB code is probably the so-called gross code~\cite{bravyi2024high}, with stabilizer generators
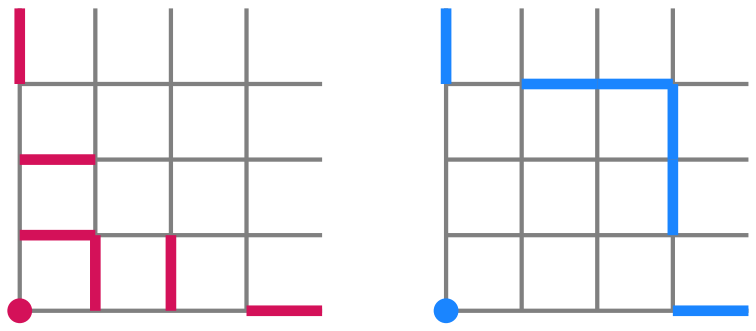
\begin{equation}\label{eq:gross-tiles}
  \grossXtc\qquad\grossZtc
\end{equation}
While the gross code usually refers to the instance on a $12\times6$ torus with code parameters $[[144,12,12]]$, we call any code with these stabilizer tiles a gross code.
It is known that under ``topological
order'', i.e., if the code distance scales with the system size, there is only one choice of $Z$-type stabilizer
given the $X$-type stabilizer and vice versa~\cite{haah2013commuting,haah2016algebraic}.  One can describe
the support of the stabilizers by a pair of polynomials $f$ and $g$ in the Laurent polynomial ring
$R=\F[x^{\pm1},y^{\pm1}]$.  For example, both stabilizers in Eq.~\eqref{eq:ex-tiles} are described by the
polynomials $f=x+y^2+x^2y$ and $g=1+xy^2+x^2y$:
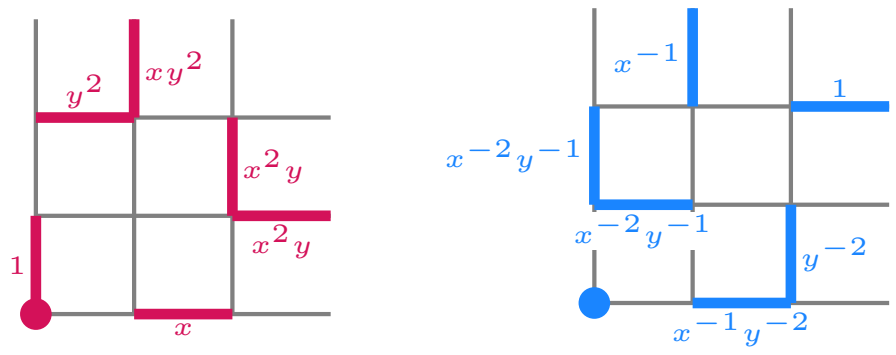
\begin{equation}\label{eq:ex-tiles-labelled}
  \exXlabtc\qquad\exZlabtc
\end{equation}
Here, $f$ and $g$ describe the horizontal and vertical support of the $X$-tile, and $\bar g$ and $\bar f$ the horizontal and vertical support of the $Z$-tile, where $\bar{\phantom{f}}$ is the antipode map $x\mapsto x^{-1}$, $y\mapsto y^{-1}$ (the $Z$-tile is $x^2y^2(\bar g,\bar f)$, i.e., its monomials are read relative to the vertex $x^2y^2$). The polynomials for the gross code in Eq.~\eqref{eq:gross-tiles} are $f=x^3+y+y^2$ and $g=y^3+x+x^2$; here, $B=4$.

Using the antipode map, one can see that the minimal weights of nontrivial logical $X$ and $Z$ operators of a BB code are the same. In fact, applying the antipode map to the lattice, exchanging the roles of the horizontal and the vertical qubits, and exchanging $X$ and $Z$ is a weight-preserving bijection of the Pauli operators that maps each $X$-tile to a $Z$-tile and vice versa. Hence, it exchanges the $X$-type and the $Z$-type stabilizers, and with that also the nontrivial $X$-type and $Z$-type logical operators.

It is well known that the polynomials are not only useful for describing the stabilizer tiles themselves, but (together with the torus size) also determine the space of logical operators of the BB code~\cite{haah2013commuting,bravyi2024high}.  More precisely, it turns out that the stabilizer
tiles given by $f$ and $g$ yield, on a torus of size $\ell\times m$, a CSS code with logical dimension
\begin{equation}\label{eq:k}
  k=2\dim_{\F}R/\langle f,\,g,\,x^\ell+1,\,y^m+1\rangle .
\end{equation}

There is a nice intuitive way of understanding logical operators of BB codes using anyons. For a second, let us look at the
infinite lattice $\mathbb{Z}^2$ with the qubits on its edges.  Each vertex again hosts an $X$- and a $Z$-tile as before.
BB codes are obtained from this by introducing periodic boundaries.  We call a collection of excited
stabilizer tiles an \textit{anyon}. An example of an anyon consisting of excited $Z$-type stabilizers only may look as follows:
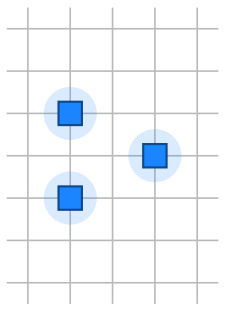
\begin{equation}\label{eq:anyon}
  \anyonpic
\end{equation}
Finitely supported Pauli operators give rise to anyons via the excitation map $\varepsilon$:
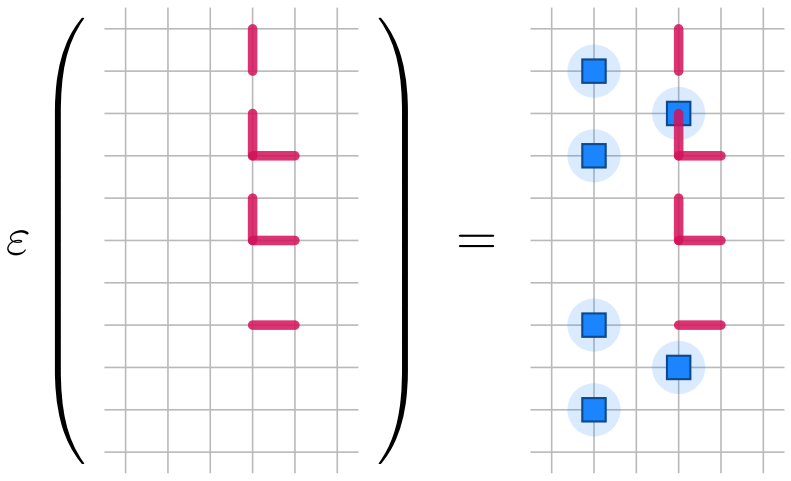
\begin{equation}\label{eq:eps}
  \varepsilon\left(\ \Ppic\ \right)\ =\ \epsPpic
\end{equation}
Here, $\varepsilon(P)$ is just the selection of stabilizers that $P$ anticommutes with.  We call two anyons $a_1$ and
$a_2$ \textit{equivalent} if there is a finitely supported Pauli operator $P$ such that $\varepsilon(P)=a_1+a_2$.  It will
be useful to think about Eq.~\eqref{eq:eps} in a macroscopic way:
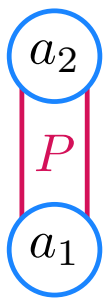
\begin{equation}\label{eq:macro}
  \macroPpic
\end{equation}

Since we only work with CSS codes, it is enough to consider $X$- and $Z$-type anyons separately.  Clearly, any anyon made
up of excited $Z$-stabilizers only can be described by an element of $R=\F[x^{\pm1},y^{\pm1}]$.  It turns out (when
labeling the edges and vertices correctly) that two such anyons $a_1$ and $a_2$ are equivalent in the sense described
above if and only if they differ by an element of the ideal generated by $f$ and $g$, i.e., $a_1+a_2\in\langle
f,g\rangle$.\footnote{Another way of saying this is that the image of $\varepsilon\colon R\times R\to R$ is $\langle
f,g\rangle$.}

Now, we make a finite CSS code out of this by introducing periodic boundary conditions.  In other words, we impose
$x^\ell=1$ and $y^m=1$.  It will be useful to write $R_{\ell,m}:=R/\langle x^\ell+1,y^m+1\rangle$.  Any finitely supported
Pauli $X$-operator on the infinite lattice, i.e., an element $P\in R\times R$, gives rise to a Pauli operator on the
torus by considering the projection of $P$ in $R_{\ell,m}\times R_{\ell,m}$. It gives rise to an anyon $\varepsilon(P)$ consisting of the
$Z$-type stabilizers that anticommute with $P$.  On the $\ell\times m$ torus, $P$ commutes with all stabilizers if the
anyon vanishes as an effect of introducing periodic boundaries.

For example, if we put the Pauli operator of Eq.~\eqref{eq:eps} on a torus of height $6$, the three excited stabilizers
at the bottom and at the top land on the same position and cancel, hence this operator is a logical operator of the BB code.
However, if we put it on a torus of height, say, $9$, the anyons do not cancel and the result is not a logical operator:
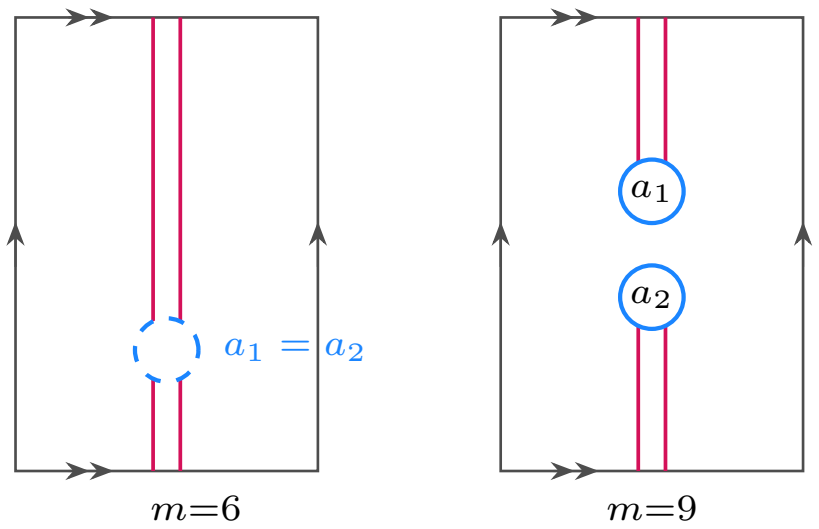
\begin{equation}\label{eq:torus}
  \begin{gathered}\toruscancel\\[-2pt] {\scriptstyle m=6}\end{gathered}
  \qquad
  \begin{gathered}\torusnocancel\\[-2pt] {\scriptstyle m=9}\end{gathered}
\end{equation}

Now, it turns out that an anyon $a$ gives rise to a logical operator on a torus of size $\ell\times m$ whenever there exists a Pauli operator $P$ such that 
$\varepsilon(P)=a+x^\ell a$ (or $\varepsilon(P)=a+y^m a$).  If $x^\ell+1$ and $y^m+1$ are in the ideal generated by $f$ and $g$, every anyon can be moved around the torus both horizontally and vertically in this way, which gives two independent logical operators per independent anyon and explains Eq.~\eqref{eq:k}. On other tori, only the anyons $a$ with $x^\ell a=a$ (respectively $y^m a=a$) in $R/\langle f,g\rangle$ can be moved around, and the count in Eq.~\eqref{eq:k} is more subtle; see~\cite{eberhardt2024logical}.

So far we have shown how to construct logical operators from anyons.  It will be useful to also go the other way
around. For that, it is technically easier to assume that the torus has dimensions $\ell\times m$ with $x^\ell+1,\,y^m+1\in\langle f,g\rangle$.  Define the map $\Phi$ that maps a logical operator $\mathcal{L}$ to
$(\Phi_{\mathrm h}(\mathcal{L}),\Phi_{\mathrm v}(\mathcal{L}))$.  For $\Phi_{\mathrm h}(\mathcal{L})$, we cut the torus
in the horizontal direction.  This gives rise to an anyon:
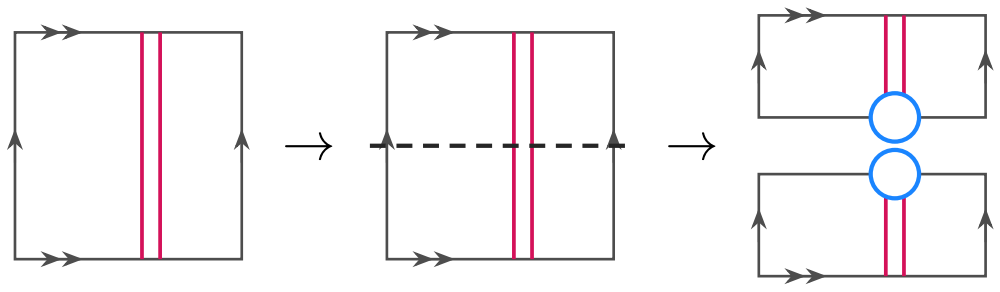
\begin{equation}\label{eq:flux-cut}
  \smalltorus{}\ \to\ \smalltorus{\draw[cutl] (-0.15,1) -- (2.15,1);}\ \to\ \fluxcut
\end{equation}
$\Phi_{\mathrm v}$ does the same in the other direction.  It is clear that, in terms of anyon classes, it does not matter
where we cut the torus in the horizontal direction, since they differ by the stabilizers anticommuting with a Pauli operator.  We show a
microscopic version of this in Appendix~\ref{app:flux}.

The converse statement of the fact that independent anyons give rise to independent logical operators is the following.
Write $\mathcal{A}:=R/\langle f,g\rangle$ for the space of anyon classes.

\begin{lemma}\label{lem:flux}
Let $x^\ell+1$ and $y^m+1$ be in $\langle f,g\rangle$, and let $\ell,m\geq B$, and let $\mathrm{Log}_X$ be the space of $X$-logical operators modulo $X$-stabilizers.  Then
\begin{equation*}
  \Phi=(\Phi_{\mathrm h},\Phi_{\mathrm v})\colon\ \mathrm{Log}_X\longrightarrow\mathcal{A}\oplus\mathcal{A}
\end{equation*}
is a bijection (in fact an isomorphism of $\F$-vector spaces).
\end{lemma}

This also tells us that there are ``perfect'' torus sizes: we call an $\ell\times m$ torus \emph{perfect} if $x^\ell+1$ and $y^m+1$ are in the ideal generated by $f$ and $g$. On a perfect torus, the logical dimension of the BB code with these stabilizer tiles is maximal, since all independent anyons on the infinite plane have been turned into logical operators. We write $\ell_*\times m_*$ for the smallest perfect torus and call it the \emph{perfect torus size}; an $\ell\times m$ torus is perfect if and only if $\ell_*$ divides $\ell$ and $m_*$ divides $m$.

It turns out that $x^6+1$ and $y^6+1$ are in the ideal for the stabilizer tiles in Eq.~\eqref{eq:ex-tiles}, and
$x^{12}+1$ and $y^{12}+1$ for the gross code in Eq.~\eqref{eq:gross-tiles}, and that these exponents are minimal.
Here, the tiles in Eq.~\eqref{eq:ex-tiles} give rise to $6$ independent anyons, and those in
Eq.~\eqref{eq:gross-tiles} to $8$.  Hence, the maximal possible logical dimensions are $12$ and $16$, respectively.  In
particular, for the code in Eq.~\eqref{eq:ex-tiles} any $6r\times6r$ torus has this logical dimension, and for the
gross code any $12r\times12r$ torus.\footnote{The original gross code is the $[[144,12,12]]$ code on a
$12\times6$ torus.  Here we see that some anyons can be moved by $6$ steps by a Pauli operator and some cannot, which is
why the dimension is $12$ and not $16$.}

This brings us to the main question of this work: for BB codes with relatively small perfect torus sizes, can we use the
fact that a small $\ell_*\times m_*$ torus contains all information about the logical qubits to exactly calculate the distance
on an $r\ell_*\times rm_*$ torus?

\section*{Easy case: a simple reduction}\label{sec:easy}

As a first approach, we try an easy reduction.  We use the code in Eq.~\eqref{eq:ex-tiles} as a running example. We only present the argument for this specific code. The same strategy works for several other BB codes; we list codes for which it works in Appendix~\ref{app:method1}. For codes with a different perfect torus size, we need to replace 6 with this number.
This code has $f=x+y^2+x^2y$ and $g=1+xy^2+x^2y$.  As mentioned before, $x^6+1$ and $y^6+1$ are in $\langle f,g\rangle$,
and the logical dimension of the $6\times6$ torus is $12$, the maximal possible.  Using standard methods~\cite{cheng2026certifying,pryadko2022qdistrnd,gurobi}, one can verify that the distance of this code is $6$.  An example of a minimal-weight logical
operator can be constructed from this operator carrying an anyon to its translation by $y^6$: 
\begin{equation}\label{eq:ex-min-logical}
  \begin{tikzpicture}[tilepic=0.3]
  \foreach \i in {-1,...,6} \draw[latt] (\i,-3.5) -- (\i,7.5);
  \foreach \j in {-3,...,7} \draw[latt] (-1.5,\j) -- (6.5,\j);
  \draw[cutl] (-0.5,-0.5) rectangle (5.5,5.5);
  \foreach \i in {0,2,4} {\draw[xop] (2,\i)--(2,\i+1); \draw[xop] (2,\i)--(3,\i);}
  \anyonat{(0,-2)} \anyonat{(1,-2)} \anyonat{(0,4)} \anyonat{(1,4)}
  \end{tikzpicture}
\end{equation}

As this operator carries an anyon to its translation by $y^6$, it naturally extends to a nontrivial logical operator of weight $6r$ on a torus of size $6r\times6r$:
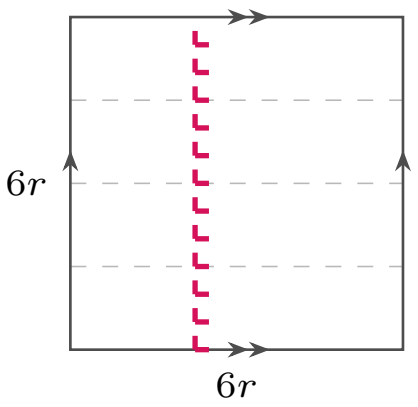
\begin{equation}\label{eq:upper}
  \begin{tikzpicture}[scale=0.55, baseline={([yshift=-0.6ex]current bounding box.center)}]
  \foreach \j in {1,2,3} \draw[latt, dashed] (0,\j) -- (4,\j);
  \draw[black!70, line width=0.5pt] (0,0) rectangle (4,4);
  \pbcbox{0}{0}{4}{4}{0.6}{0.6}
  \foreach \k in {0,...,11} {\draw[Xc, line width=1pt] (1.5,\k/3) -- (1.5,\k/3+1/6); \draw[Xc, line width=1pt] (1.5,\k/3) -- (1.5+1/6,\k/3);}
  \node[font=\scriptsize, anchor=north] at (2,-0.05) {$6r$};
  \node[font=\scriptsize, anchor=east] at (-0.05,2) {$6r$};
  \end{tikzpicture}
\end{equation}
With that, we
immediately see that the distance of this code is $\le 6r$.  It is, however, not immediate that there is no shorter
logical operator on the $6r\times6r$ torus.  Using the running example, we now present our first and easiest proof
technique to lower bound the distance.

For that, take a nontrivial logical operator $\mathcal{L}$. By Lemma~\ref{lem:flux}, $\Phi_{\mathrm h}(\mathcal{L})\neq0$ or $\Phi_{\mathrm v}(\mathcal{L})\neq0$. We assume $\Phi_{\mathrm h}(\mathcal{L})\neq0$; we will also need to treat the case $\Phi_{\mathrm h}(\mathcal{L})=0$ and $\Phi_{\mathrm v}(\mathcal{L})\neq0$, which works analogously with the roles of the horizontal and the vertical direction exchanged.  We now introduce the condition $x^6+1=0$, that is, we
slice the $6r\times6r$ torus into $r$ vertical slices of width $6$ and overlay them modulo 2.  A logical
operator on the $6r\times6r$ torus maps to a logical operator on the $6\times6r$ torus.  Since $x^6+1\in\langle
f,g\rangle$, $\Phi_{\mathrm h}(\mathcal{L})\neq0$ is not affected by this, so the resulting operator is still
nontrivial:
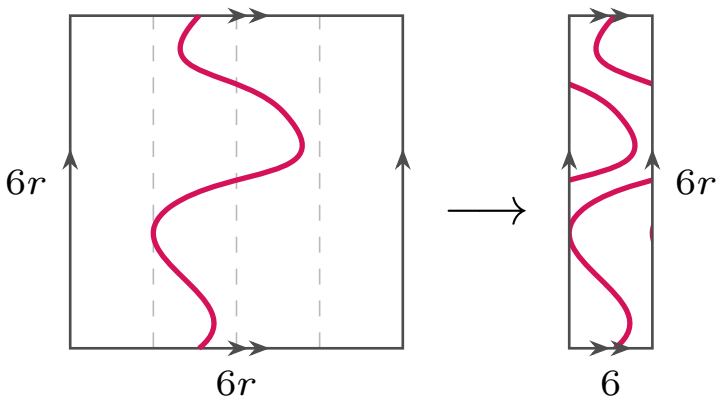
\begin{equation}\label{eq:slice}
  \begin{tikzpicture}[scale=0.55, baseline={([yshift=-0.6ex]current bounding box.center)}]
  \def\wig{(1.55,0) .. controls (2.3,0.6) and (0.4,1.1) .. (1.2,1.7) .. controls (1.9,2.2) and (3.3,2.0) .. (2.6,2.8)
        .. controls (2.1,3.4) and (0.8,3.2) .. (1.55,4)}
  \foreach \i in {1,2,3} \draw[latt, dashed] (\i,0) -- (\i,4);
  \draw[black!70, line width=0.5pt] (0,0) rectangle (4,4);
  \pbcbox{0}{0}{4}{4}{0.6}{0.6}
  \draw[Xc, line width=1pt] \wig;
  \node[font=\scriptsize, anchor=north] at (2,-0.05) {$6r$};
  \node[font=\scriptsize, anchor=east] at (-0.05,2) {$6r$};
  \end{tikzpicture}
  \ \longrightarrow\
  \begin{tikzpicture}[scale=0.55, baseline={([yshift=-0.6ex]current bounding box.center)}]
  \def\wig{(1.55,0) .. controls (2.3,0.6) and (0.4,1.1) .. (1.2,1.7) .. controls (1.9,2.2) and (3.3,2.0) .. (2.6,2.8)
        .. controls (2.1,3.4) and (0.8,3.2) .. (1.55,4)}
  \begin{scope}\clip (0,0) rectangle (1,4);
  \foreach \i in {0,1,2,3} \draw[Xc, line width=1pt, xshift=-\i cm] \wig;
  \end{scope}
  \draw[black!70, line width=0.5pt] (0,0) rectangle (1,4);
  \pbcbox{0}{0}{1}{4}{0.6}{0.75}
  \node[font=\scriptsize, anchor=north] at (0.5,-0.05) {$6$};
  \node[font=\scriptsize, anchor=west] at (1.05,2) {$6r$};
  \end{tikzpicture}
\end{equation}

It is clear that the resulting operator on the $6\times6r$ torus has weight at most the weight of the whole operator
on the $6r\times6r$ torus.  Hence, if we can lower bound the weight of this operator by $6r$, we are done.

Now, we slice the $6\times6r$ torus into cylinders of size $6\times6$. Here, a cylinder of size $6\times6$ consists of all horizontal and vertical edges whose left, respectively lower, endpoint lies in one of $6$ consecutive rows.  This cuts the Pauli operator into pieces.  Note
that these pieces are not necessarily logical operators of a $6\times6$ torus when introducing periodic boundaries: they
carry anyons from one side of the cylinder to the other side. More precisely, such a piece may anticommute with the stabilizer generators anchored in the two rows below the cylinder
and in the two highest rows of the cylinder, i.e., those that are only partially supported inside the cylinder (see,
e.g., Eq.~\eqref{eq:cA-cheat} below).  While the anyons on both sides are equivalent, they may
have different patterns:
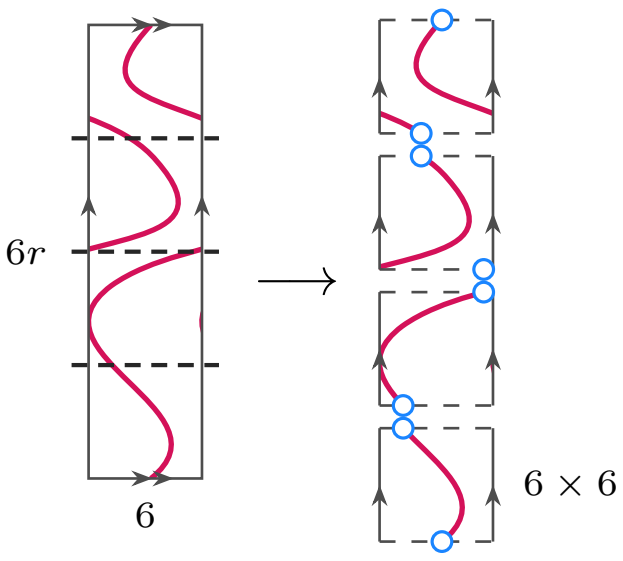
\begin{equation}\label{eq:cylinders}
  \begin{tikzpicture}[scale=0.75, baseline={([yshift=-0.6ex]current bounding box.center)}]
  \def\wig{(1.55,0) .. controls (2.3,0.6) and (0.4,1.1) .. (1.2,1.7) .. controls (1.9,2.2) and (3.3,2.0) .. (2.6,2.8)
        .. controls (2.1,3.4) and (0.8,3.2) .. (1.55,4)}
  \begin{scope}\clip (0,0) rectangle (1,4);
  \foreach \i in {0,1,2,3} \draw[Xc, line width=1pt, xshift=-\i cm] \wig;
  \end{scope}
  \foreach \j in {1,2,3} \draw[cutl] (-0.15,\j) -- (1.15,\j);
  \draw[black!70, line width=0.5pt] (0,0) rectangle (1,4);
  \pbcbox{0}{0}{1}{4}{0.625}{0.75}
  \node[font=\scriptsize, anchor=north] at (0.5,-0.05) {$6$};
  \node[font=\scriptsize, anchor=east] at (-0.2,2) {$6r$};
  \end{tikzpicture}
  \ \longrightarrow\
  \begin{tikzpicture}[scale=0.75, baseline={([yshift=-0.6ex]current bounding box.center)},
      cany/.style={circle, draw=Zc, line width=0.6pt, fill=white, minimum size=0.13cm, inner sep=0pt}]
  \def\wig{(1.55,0) .. controls (2.3,0.6) and (0.4,1.1) .. (1.2,1.7) .. controls (1.9,2.2) and (3.3,2.0) .. (2.6,2.8)
        .. controls (2.1,3.4) and (0.8,3.2) .. (1.55,4)}
  \begin{scope}[yshift=0cm]
  \begin{scope}\clip (0,0) rectangle (1,1);
  \foreach \i in {0,1,2,3} \draw[Xc, line width=1pt, xshift=-\i cm] \wig;
  \end{scope}
  \draw[black!70, dashed, line width=0.5pt] (0,0) -- (1,0) (0,1) -- (1,1);
  \draw[black!70, line width=0.5pt] (0,0) -- (0,1) (1,0) -- (1,1);
  \pbcsides{0}{0}{1}{1}{0.5}
  \node[cany] at (0.55,0) {}; \node[cany] at (0.208,1) {};
  \end{scope}
  \begin{scope}[yshift=0.2cm]
  \begin{scope}\clip (0,1) rectangle (1,2);
  \foreach \i in {0,1,2,3} \draw[Xc, line width=1pt, xshift=-\i cm] \wig;
  \end{scope}
  \draw[black!70, dashed, line width=0.5pt] (0,1) -- (1,1) (0,2) -- (1,2);
  \draw[black!70, line width=0.5pt] (0,1) -- (0,2) (1,1) -- (1,2);
  \pbcsides{0}{1}{1}{2}{0.5}
  \node[cany] at (0.208,1) {}; \node[cany] at (0.918,2) {};
  \end{scope}
  \begin{scope}[yshift=0.4cm]
  \begin{scope}\clip (0,2) rectangle (1,3);
  \foreach \i in {0,1,2,3} \draw[Xc, line width=1pt, xshift=-\i cm] \wig;
  \end{scope}
  \draw[black!70, dashed, line width=0.5pt] (0,2) -- (1,2) (0,3) -- (1,3);
  \draw[black!70, line width=0.5pt] (0,2) -- (0,3) (1,2) -- (1,3);
  \pbcsides{0}{2}{1}{3}{0.5}
  \node[cany] at (0.918,2) {}; \node[cany] at (0.367,3) {};
  \end{scope}
  \begin{scope}[yshift=0.6cm]
  \begin{scope}\clip (0,3) rectangle (1,4);
  \foreach \i in {0,1,2,3} \draw[Xc, line width=1pt, xshift=-\i cm] \wig;
  \end{scope}
  \draw[black!70, dashed, line width=0.5pt] (0,3) -- (1,3) (0,4) -- (1,4);
  \draw[black!70, line width=0.5pt] (0,3) -- (0,4) (1,3) -- (1,4);
  \pbcsides{0}{3}{1}{4}{0.5}
  \node[cany] at (0.367,3) {}; \node[cany] at (0.55,4) {};
  \end{scope}
  \node[font=\scriptsize, anchor=west] at (1.1,0.5) {$6\times6$};
  \end{tikzpicture}
\end{equation}
We show how we do this in a microscopic picture in Appendix~\ref{app:flux}. The key observation for this first method is that if we can lower bound (using a computer search) the weight of any
Pauli operator carrying an anyon from the bottom to the top of a $6\times6$ cylinder by $\beta$, then the distance on
the $6r\times6r$ torus is at least $\beta r$.  For this code, it turns out that $\beta=6$.  In this way, we have shown
that for any $r$, the BB code coming from $f,g$ on a $6r\times6r$ torus has distance exactly $6r$.  To be precise, this also uses the same bound for logical operators with $\Phi_{\mathrm v}(\mathcal{L})\neq0$ and for $Z$-type logical operators, which is obtained in the same way in the next section.  In the next section,
we see how one can bound $\beta$.

\section*{Finding $\beta$ using the transfer graph}\label{sec:transfer}

To bound $\beta$ from below, we introduce the \textit{transfer graph}. To construct the transfer graph, we consider the infinite cylinder that arises by introducing the periodicity $x^6 = 1$.  The transfer
graph has as vertices $v\in V$ the possible anyon patterns within $B-1 = 2$ rows that carry a nontrivial anyon.  There is a directed edge between two patterns if
there is a Pauli operator taking a pattern $\tau$ to a pattern $\tau'$ one row higher. More precisely, there is $P$ supported in the row right above $\tau$ such that $\varepsilon(P) = \tau + y\tau'$.  The weight of this edge is the
minimal weight of a Pauli operator achieving this. Note that there can be edges of weight $0$ (when $\tau=y\tau'$, i.e., both patterns consist of the same excited stabilizers and no Pauli operator is needed) and edges from a pattern to itself (when a Pauli operator in a single row moves the whole pattern up by one row).  For the code in Eq.~\eqref{eq:ex-tiles} ($B=3$) on a cylinder of
width $6$ (periodic in the horizontal direction), an edge of weight $1$ looks as follows:
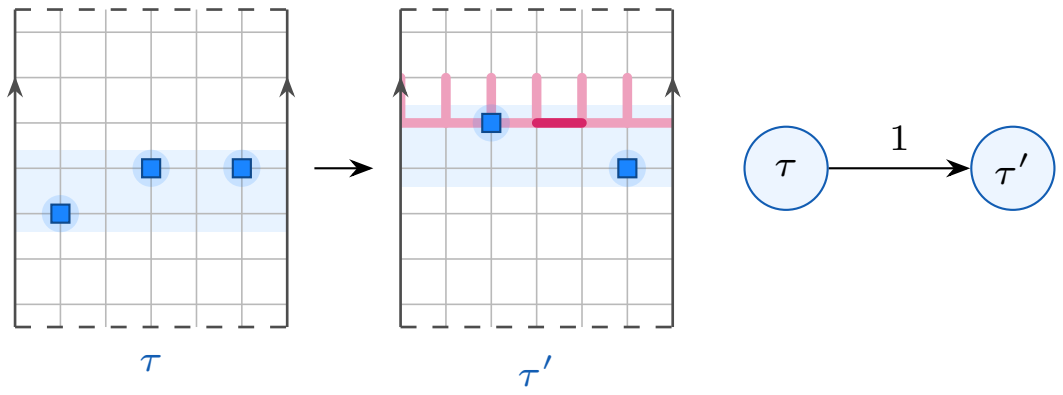
\begin{equation}\label{eq:transfer-edge}
  \begin{tikzpicture}[scale=0.3, anyon/.append style={minimum size=3.4pt}, anyonh/.append style={minimum size=7pt}, baseline={([yshift=-0.6ex]current bounding box.center)}]
  \begin{scope}[shift={(0,0)}]
  \fill[Zc!10] (0,-0.4) rectangle (6,1.4);
  \begin{scope}\clip (0,-2.5) rectangle (6,4.5);
  \foreach \i in {0,...,6} \draw[latt] (\i,-2.5) -- (\i,4.5);
  \foreach \j in {-2,...,4} \draw[latt] (0,\j) -- (6,\j);

  \anyonat{(-5,0)}
  \anyonat{(1,0)}
  \anyonat{(7,0)}
  \anyonat{(-3,1)}
  \anyonat{(3,1)}
  \anyonat{(9,1)}
  \anyonat{(-1,1)}
  \anyonat{(5,1)}
  \anyonat{(11,1)}
  \end{scope}
  \draw[black!70, line width=0.5pt] (0,-2.5) -- (0,4.5) (6,-2.5) -- (6,4.5);
  \draw[black!70, dashed, line width=0.5pt] (0,-2.5) -- (6,-2.5) (0,4.5) -- (6,4.5);
  \pbcsides{0}{-2.5}{6}{4.5}{0.79}

  \end{scope}
  \begin{scope}[shift={(8.5,0)}]
  \fill[Zc!10] (0,0.6) rectangle (6,2.4);
  \begin{scope}\clip (0,-2.5) rectangle (6,4.5);
  \foreach \i in {0,...,6} \draw[latt] (\i,-2.5) -- (\i,4.5);
  \foreach \j in {-2,...,4} \draw[latt] (0,\j) -- (6,\j);

  \foreach \i in {0,...,5} {\draw[xopf] (\i,2)--(\i+1,2); \draw[xopf] (\i,2)--(\i,3);}
  \anyonat{(-1,1)}
  \anyonat{(5,1)}
  \anyonat{(11,1)}
  \anyonat{(-4,2)}
  \anyonat{(2,2)}
  \anyonat{(8,2)}
  \end{scope}
  \draw[black!70, line width=0.5pt] (0,-2.5) -- (0,4.5) (6,-2.5) -- (6,4.5);
  \draw[black!70, dashed, line width=0.5pt] (0,-2.5) -- (6,-2.5) (0,4.5) -- (6,4.5);
  \pbcsides{0}{-2.5}{6}{4.5}{0.79}

  \draw[xop] (3,2)--(4,2);
  \end{scope}
  \node[font=\scriptsize, text=Zc!70!black, anchor=north] at (3,-2.7) {$\tau$};
  \node[font=\scriptsize, text=Zc!70!black, anchor=north] at (11.5,-2.7) {$\tau'$};
  \draw[-{Stealth[length=1.6mm]}] (6.6,1) -- (7.9,1);
  \begin{scope}[every node/.style={font=\scriptsize}]
    \node[circle, draw=Zc!70!black, fill=Zc!8, minimum size=0.55cm, inner sep=0pt] (t) at (17,1) {$\tau$};
    \node[circle, draw=Zc!70!black, fill=Zc!8, minimum size=0.55cm, inner sep=0pt] (tp) at (22,1) {$\tau'$};
    \draw[-{Stealth[length=1.6mm]}] (t) -- node[above]{$1$} (tp);
  \end{scope}
  \end{tikzpicture}
\end{equation}

We show the whole transfer graph (for a cylinder of width $2$, where it is small enough to draw) in
Appendix~\ref{app:transfer}.

A Pauli operator carrying an anyon from the bottom of a $6\times6$ cylinder to the top is a path of length $6$ in the transfer graph. Therefore, bounding $\beta$ from the previous section means showing that any path of length $6$ in the graph has weight at
least $6$ (here, the weight of a path is the sum of the weights of the edges it uses).  Since the graph and the path
length $6$ are independent of $r$, this can be done by a search over all paths of length $6$.\footnote{For the $\Phi_{\mathrm h}$ case, the graph has $4032$ vertices (the anyon patterns with nonzero anyon class out of $2^{12}=4096$) and
$129{,}024$ edges, i.e., $32$ outgoing edges per vertex.  Hence there are $4032\cdot32^6\approx4.3\times10^{12}$ paths
of length $6$.  Instead of listing them one by one, we compute the minimal weight of all paths of length $1,2,\dots,6$
by dynamic programming (min-plus matrix multiplication), which takes seconds.}  Building the transfer graph in the other direction, i.e., for operators with $\Phi_{\mathrm v}(\mathcal{L})\neq0$,
as well as applying the procedure for $Z$-type operators, we find in the same way that any path of length $6$ has weight at least $6$. This method is very simple but works for many examples of BB codes, see Appendix~\ref{app:method1}.

\section*{Cheating operators and feasible potentials}\label{sec:potential}

The proof for the code in the previous section was very straightforward.  It turns out, though, that it is not always as
simple.  Consider, for example, the following stabilizer tiles:
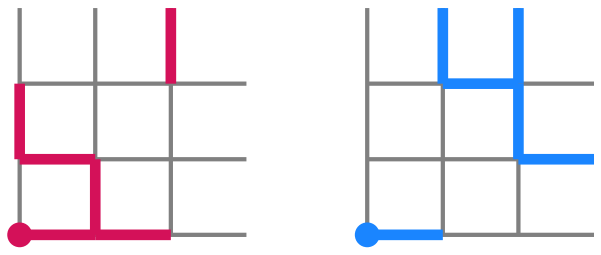
\begin{equation}\label{eq:cA-tiles}
  \cBXtc\qquad\cBZtc
\end{equation}
They arise from the polynomials $f=1+x+y$ and $g=x+y+x^2y^2$, and again, $x^6+1$ and $y^6+1$ are in
$\langle f,g\rangle$.  On a $6\times6$ torus, the distance is $6$, yielding a $[[72,8,6]]$ code.  However, on a
$6\times6$ cylinder, we find the following operator of weight $5$ carrying an anyon from the bottom to the top:
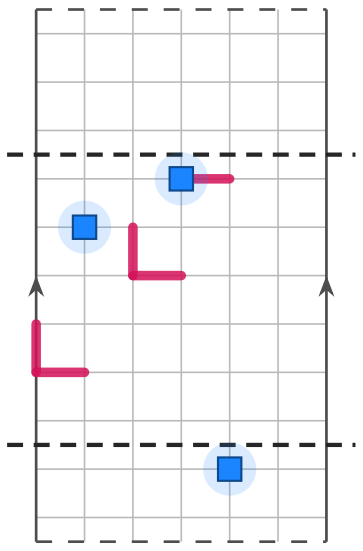
\begin{equation}\label{eq:cA-cheat}
  \begin{tikzpicture}[scale=0.32, baseline={([yshift=-0.6ex]current bounding box.center)}]
  \foreach \i in {0,...,6} \draw[latt] (\i,-2.5) -- (\i,8.5);
  \foreach \j in {-2,...,8} \draw[latt] (0,\j) -- (6,\j);
  \draw[black!70, line width=0.5pt] (0,-2.5) -- (0,8.5) (6,-2.5) -- (6,8.5);
  \draw[black!70, dashed, line width=0.5pt] (0,-2.5) -- (6,-2.5) (0,8.5) -- (6,8.5);
  \pbcsides{0}{-2.5}{6}{8.5}{0.5}
  \draw[cutl] (-0.6,-0.5) -- (6.6,-0.5); \draw[cutl] (-0.6,5.5) -- (6.6,5.5);
  \draw[xop] (0,1)--(1,1); \draw[xop] (2,3)--(3,3); \draw[xop] (3,5)--(4,5); \draw[xop] (0,1)--(0,2); \draw[xop] (2,3)--(2,4);
  \anyonat{(4,-1)} \anyonat{(1,4)} \anyonat{(3,5)}
  \end{tikzpicture}
\end{equation}
In other words, there is a path of length $6$ with weight $5$, and the method from the last section fails.

The task is still to bound the weight of a logical operator $\mathcal{L}$ with $\Phi_{\mathrm h}(\mathcal{L})\neq0$ on a
$6r\times6r$ torus.  As in the previous section, we introduce the periodicity $x^6+1=0$, leaving us with a logical
operator on a $6\times6r$ torus.  Cutting the torus open in the horizontal direction, we obtain an operator that carries
an anyon pattern from the bottom of the cylinder to the same pattern on the top. In
terms of the transfer graph, such an operator is a closed walk of length $6r$.  If we can show that the sum of the edge
weights over any closed walk of length $6r$ is at least $6r$, we are done.

To show lower bounds on the weight of any closed walk of length $6r$, we use the concept of a \textit{feasible
potential}~\cite{gallai1958maximum,ford1956network,bellman1958routing,johnson1977efficient,karp1978characterization}.
A feasible potential is a map $\psi\colon V\to\mathbb{R}$ such that for all edges $\tau\to\tau'$
\begin{equation}\label{eq:potential}
  w(\tau\to\tau')\ \ge\ 1+\psi(\tau')-\psi(\tau).
\end{equation}

Let us say such a $\psi$ exists.  Take any closed walk $\tau_0\to\tau_1\to\dots\to\tau_n=\tau_0$.  Then the sum of the edge
weights of this closed walk is at least $n$:
\begin{equation}\label{eq:telescope}
\begin{aligned}
  \sum_{i=1}^{n} w(\tau_{i-1}\to\tau_i)
  &\ \ge\ \sum_{i=1}^{n}\bigl(1+\psi(\tau_i)-\psi(\tau_{i-1})\bigr)\\
  &\ =\ n+\psi(\tau_n)-\psi(\tau_0)\ =\ n.
\end{aligned}
\end{equation}
In other words, the existence of a feasible potential ensures that in any closed walk in the graph, the average weight of an edge is at least 1. The following is an example of a graph that has a feasible potential and for which therefore any closed walk of length $n$ has weight at least $n$. 

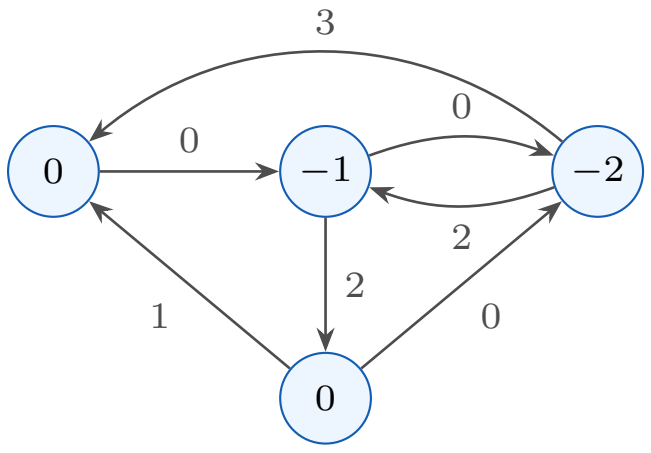
\begin{equation}\label{eq:potential-example}
  \begin{tikzpicture}[baseline={([yshift=-0.6ex]current bounding box.center)}, >={Stealth[length=1.6mm]},
      v/.style={circle, draw=Zc!70!black, fill=Zc!8, minimum size=0.6cm, inner sep=0pt, font=\scriptsize},
      e/.style={->, black!70, line width=0.5pt},
      every node/.style={font=\scriptsize}]
    \node[v] (a) at (0,0)    {$0$};
    \node[v] (b) at (1.8,0)  {$-1$};
    \node[v] (c) at (3.6,0)  {$-2$};
    \node[v] (d) at (1.8,-1.5) {$0$};
    \draw[e] (a) -- node[above]{$0$} (b);
    \draw[e] (b) to[bend left=20] node[above]{$0$} (c);
    \draw[e] (c) to[bend left=20] node[below]{$2$} (b);
    \draw[e] (c) to[bend right=40] node[above]{$3$} (a);
    \draw[e] (b) -- node[right]{$2$} (d);
    \draw[e] (d) -- node[below left]{$1$} (a);
    \draw[e] (d) -- node[below right]{$0$} (c);
  \end{tikzpicture}
\end{equation}

For bigger graphs like our transfer graphs, the feasible potential is a powerful tool: Feasible potentials can be found efficiently using the Bellman--Ford algorithm~\cite{ford1956network,bellman1958routing}, see Appendix~\ref{app:bellman}. For the stabilizer tiles in Eq.~\eqref{eq:cA-tiles}, one can indeed find a feasible potential for both the vertical and the horizontal direction and for both the $X$ and the $Z$ basis. Hence, the minimal weight of a nontrivial logical operator on a $6r\times 6r$ torus is at least $6r$. Moreover, this code admits an operator of weight $6$ that moves a single anyon by $x^6y^6$, i.e., six steps up and six steps to the right (left picture). Stitching $r$ copies of it together diagonally gives a logical operator of weight $6r$ on the $6r\times6r$ torus (right picture), which shows that the distance is precisely $6r$:

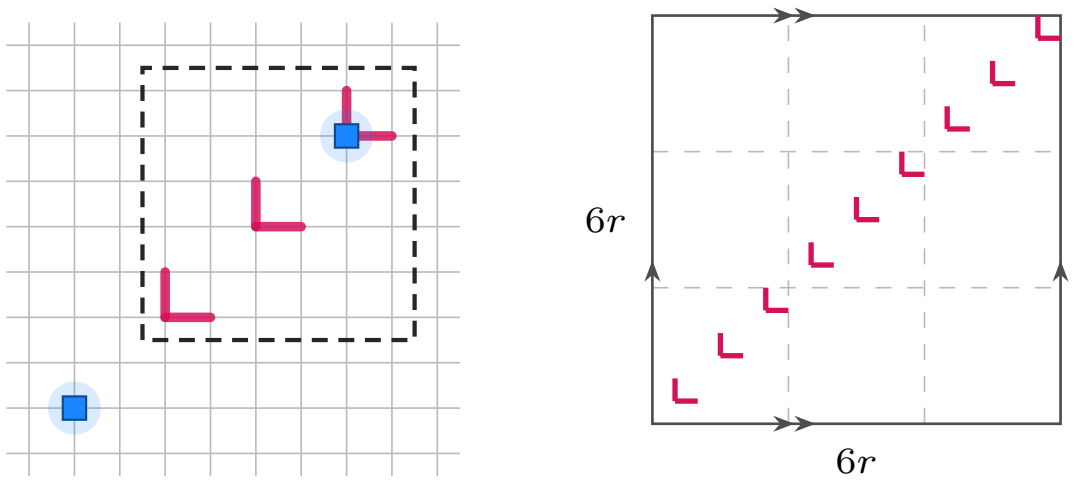
\begin{equation}\label{eq:cA-upper}
  \begin{tikzpicture}[scale=0.3, baseline={([yshift=-0.6ex]current bounding box.center)}]
  \foreach \i in {-1,...,8} \draw[latt] (\i,-3.5) -- (\i,6.5);
  \foreach \j in {-3,...,6} \draw[latt] (-1.5,\j) -- (8.5,\j);
  \draw[cutl] (1.5,-0.5) rectangle (7.5,5.5);
  \draw[xop] (2,0)--(3,0); \draw[xop] (4,2)--(5,2); \draw[xop] (6,4)--(7,4);
  \draw[xop] (2,0)--(2,1); \draw[xop] (4,2)--(4,3); \draw[xop] (6,4)--(6,5);
  \anyonat{(0,-2)} \anyonat{(6,4)}
  \end{tikzpicture}
  \qquad
  \begin{tikzpicture}[scale=0.9, baseline={([yshift=-0.6ex]current bounding box.center)}]
  \foreach \j in {1,2} {\draw[latt, dashed] (0,\j) -- (3,\j); \draw[latt, dashed] (\j,0) -- (\j,3);}
  \draw[black!70, line width=0.5pt] (0,0) rectangle (3,3);
  \pbcbox{0}{0}{3}{3}{0.4}{0.4}
  \foreach \k in {0,...,2} {\begin{scope}[shift={(\k+0.1667,\k+0.1667)}, x=0.16667cm, y=0.16667cm]
    \draw[Xc, line width=1pt] (0,0)--(1,0) (2,2)--(3,2) (4,4)--(5,4) (0,0)--(0,1) (2,2)--(2,3) (4,4)--(4,5);
  \end{scope}}
  \node[font=\scriptsize, anchor=north] at (1.5,-0.05) {$6r$};
  \node[font=\scriptsize, anchor=east] at (-0.05,1.5) {$6r$};
  \end{tikzpicture}
\end{equation}

We finish this section by commenting on the operator in Eq.~\eqref{eq:cA-cheat}: Since there exists a feasible potential in the transfer graph, the operator in Eq.~\eqref{eq:cA-cheat} must have been ``borrowing'' from
the parts that extend it to a logical operator.  Indeed, it turns out that any operator on the adjacent $6\times6$ cylinder completing the operator in
Eq.~\eqref{eq:cA-cheat} to a logical operator on a $6\times12$ torus must have weight at least $7$, so that the
resulting logical operator has weight at least $12$.  An example of such a minimal completion, together with the anyons of
Eq.~\eqref{eq:cA-cheat} at which the two parts meet, is the following (in light red the operator from before):
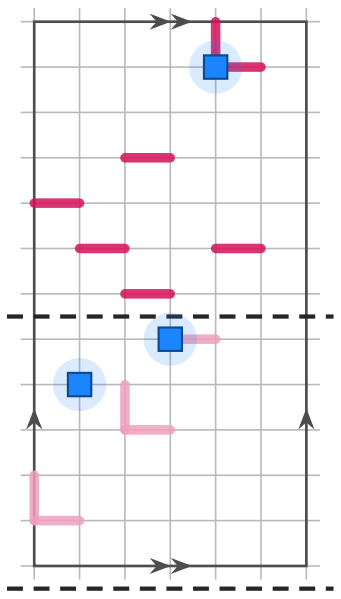
\begin{equation}\label{eq:cA-finish}
  \begin{tikzpicture}[scale=0.3, baseline={([yshift=-0.6ex]current bounding box.center)}]
  \foreach \i in {0,...,6} \draw[latt] (\i,-0.3) -- (\i,12.3);
  \foreach \j in {0,...,12} \draw[latt] (-0.3,\j) -- (6.3,\j);
  \draw[black!70, line width=0.5pt] (0,0) rectangle (6,12);
  \pbcbox{0}{0}{6}{12}{0.29}{0.58}
  \draw[cutl] (-0.6,-0.5) -- (6.6,-0.5); \draw[cutl] (-0.6,5.5) -- (6.6,5.5);
  \draw[xop, Xc!40] (0,1)--(1,1); \draw[xop, Xc!40] (2,3)--(3,3); \draw[xop, Xc!40] (3,5)--(4,5); \draw[xop, Xc!40] (0,1)--(0,2); \draw[xop, Xc!40] (2,3)--(2,4);
  \draw[xop] (0,8)--(1,8); \draw[xop] (1,7)--(2,7); \draw[xop] (2,6)--(3,6); \draw[xop] (2,9)--(3,9); \draw[xop] (4,7)--(5,7); \draw[xop] (4,11)--(5,11); \draw[xop] (4,11)--(4,12);
  \anyonat{(4,11)} \anyonat{(1,4)} \anyonat{(3,5)}
  \end{tikzpicture}
\end{equation}

\section*{The gross code}\label{sec:hard}

Transfer graphs and feasible potentials provide a powerful method to lower bound the distance of BB codes.  However, when the product of perfect torus size and ``box size minus one'' becomes too big, this method becomes infeasible.  Due to its popularity, we would like to formally calculate the distance of the gross code. Here, the stabilizer generators (depicted in Eq.~\eqref{eq:gross-tiles}) are specified by $f = x^3 + y + y^2$ and $g = y^3 + x + x^2$, and $x^{12}+1, y^{12}+1 \in \langle f,g\rangle$.

We first notice that on a $12\times 12$ patch, we can find an operator of weight 12 that moves an anyon by $x^{-12}y^{12}$ showing that the distance on a $12r\times 12r$ torus is at most $12r$:

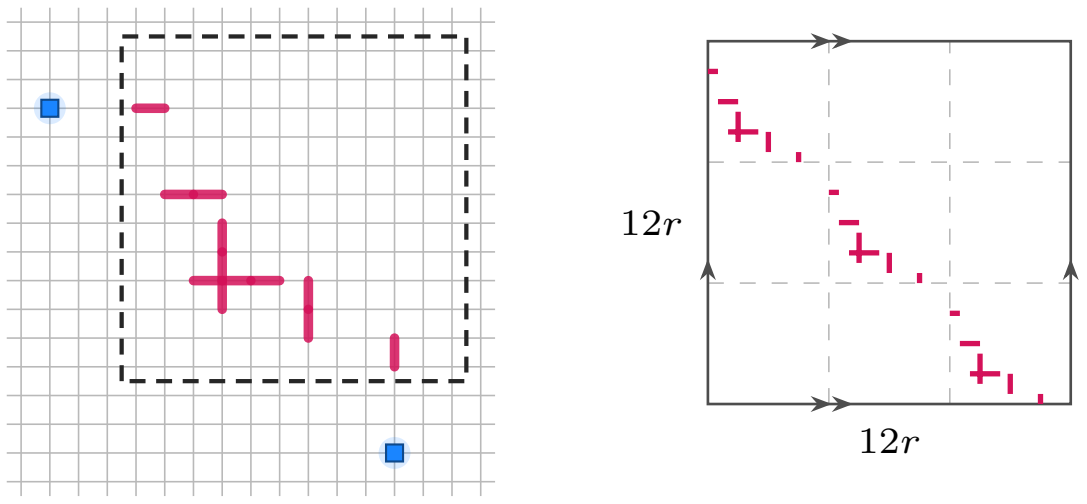
\begin{equation}\label{eq:gross-upper}
  \begin{tikzpicture}[scale=0.19, baseline={([yshift=-0.6ex]current bounding box.center)}, anyon/.append style={minimum size=3.2pt}, anyonh/.append style={minimum size=6pt}]
  \foreach \i in {-4,...,12} \draw[latt] (\i,-4.5) -- (\i,12.5);
  \foreach \j in {-4,...,12} \draw[latt] (-4.5,\j) -- (12.5,\j);
  \draw[cutl] (-0.5,-0.5) rectangle (11.5,11.5);
  \draw[xop] (0,9)--(1,9); \draw[xop] (1,6)--(2,6); \draw[xop] (2,3)--(3,3); \draw[xop] (2,6)--(3,6); \draw[xop] (3,3)--(4,3); \draw[xop] (4,3)--(5,3);
  \draw[xop] (3,2)--(3,3); \draw[xop] (3,3)--(3,4); \draw[xop] (3,4)--(3,5); \draw[xop] (6,1)--(6,2); \draw[xop] (6,2)--(6,3); \draw[xop] (9,0)--(9,1);
  \anyonat{(9,-3)} \anyonat{(-3,9)}
  \end{tikzpicture}
  \qquad
  \begin{tikzpicture}[scale=0.8, baseline={([yshift=-0.6ex]current bounding box.center)}]
  \foreach \j in {1,2} {\draw[latt, dashed] (0,\j) -- (3,\j); \draw[latt, dashed] (\j,0) -- (\j,3);}
  \draw[black!70, line width=0.5pt] (0,0) rectangle (3,3);
  \pbcbox{0}{0}{3}{3}{0.4}{0.4}
  \foreach \c/\k in {2/0,1/1,0/2} {\begin{scope}[shift={(\c,\k)}, x=0.08333cm, y=0.08333cm]
    \draw[Xc, line width=1pt] (0,9)--(1,9) (1,6)--(3,6) (2,3)--(5,3) (3,2)--(3,5) (6,1)--(6,3) (9,0)--(9,1);
  \end{scope}}
  \node[font=\scriptsize, anchor=north] at (1.5,-0.05) {$12r$};
  \node[font=\scriptsize, anchor=east] at (-0.05,1.5) {$12r$};
  \end{tikzpicture}
\end{equation}

We mention that the gross code also admits a cheating operator that we depict in Appendix~\ref{app:gross-cheat}.

One could, in principle, try to build the transfer graph for the $12\times12$ cylinder, find a feasible potential, and
try to lower bound the distance with that.  However, the number of possible anyon patterns (and with that, the number
of vertices of the transfer graph) would be $2^{3\cdot12}=2^{36}\approx6.9\times10^{10}$, since $B-1=3$ rows of width
$12$ have to be stored.  For the code in the previous section, the number was only $2^{2\cdot6}=4096$.

\begin{figure*}[t]
\centering
\input{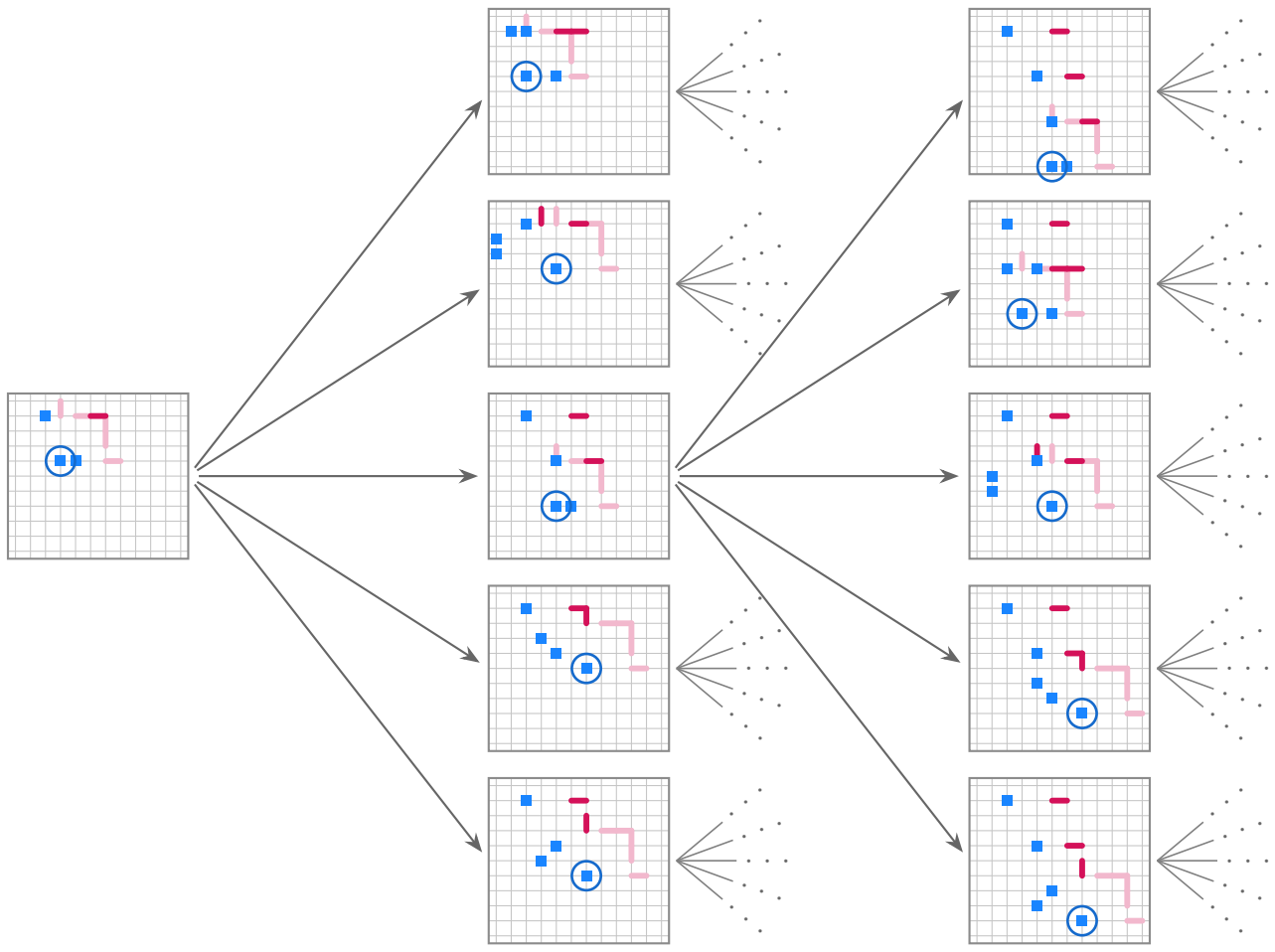}
\caption{Branching algorithm for the gross code. Blue squares mark the anchors of the $Z$-stabilizers that anticommute with the current operator; the circled one is the one we branch on. Left: a root qubit (red); the light-red qubits are the other qubits of the circled stabilizer, one of which must be in the support of the operator. Middle: the resulting five branches, each again with the candidate qubits of an anticommuting stabilizer in light red. Right: the five branches arising from the middle one.}\label{fig:branch}
\end{figure*}

For the gross code, we therefore split the argument into two cases. Again, we will pick an arbitrary logical $X$ operator $\mathcal{L}$ such that $\Phi_{\mathrm h}(\mathcal{L})\neq 0$. For the gross code, this is enough: since $f(y,x)=g(x,y)$, reflecting the lattice along the diagonal (which exchanges horizontal and vertical edges) maps the stabilizer group to itself, preserves the weight of every operator, and exchanges $\Phi_{\mathrm h}$ and $\Phi_{\mathrm v}$. We will first show that the weight of $\mathcal{L}$ must be at least $12r$ if after introducing the periodicity $x^6 = 1$ the image of $\mathcal{L}$ does not map to zero under $\Phi_{\mathrm h}$. For the first case, we use the same method as in the section before. Then, we will bound the weight of any operator whose image under introducing $x^6 = 1$ is trivial. 

\textit{Case 1: ---} Start as before with any logical operator $\mathcal{L}$ such that $\Phi_{\mathrm h}(\mathcal{L})\neq 0$.  Instead of introducing the periodicity $x^{12}+1$, we introduce the
periodicity $x^6+1$.  On the resulting $6\times12r$ torus, this is still a logical operator, i.e., an operator commuting with all stabilizers.  However, since
$1+x^6\notin\langle f,g\rangle$, this operation may collapse $\mathcal{L}$ to an operator on which $\Phi_{\mathrm h}$ vanishes (in fact, this might collapse it to a trivial logical operator).  This is exactly the case if $\Phi_{\mathrm h}(\mathcal{L})\in(1+x^6)\mathcal{A}$.
For example, on the $24\times24$ torus, the operator $\mathcal{L}=(1+x^6)Q$ is a nontrivial logical operator whenever
$Q$ is a logical operator with $(1+x^6)\Phi_{\mathrm h}(Q)\neq0$, but it collapses to zero:
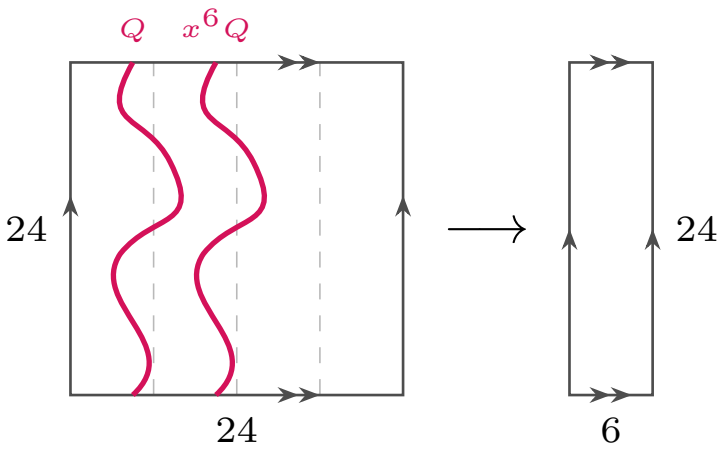
\begin{equation}\label{eq:collapse}
  \begin{tikzpicture}[scale=0.55, baseline={([yshift=-0.6ex]cmid)}]
  \coordinate (cmid) at (0,2);
  \def\wigg{(0.75,0) .. controls (1.4,0.6) and (0.2,1.1) .. (0.6,1.7) .. controls (1.0,2.2) and (1.6,2.0) .. (1.2,2.8)
        .. controls (0.9,3.4) and (0.3,3.2) .. (0.75,4)}
  \foreach \i in {1,2,3} \draw[latt, dashed] (\i,0) -- (\i,4);
  \draw[black!70, line width=0.5pt] (0,0) rectangle (4,4);
  \pbcbox{0}{0}{4}{4}{0.6}{0.75}
  \draw[Xc, line width=1pt] \wigg;
  \draw[Xc, line width=1pt, xshift=1cm] \wigg;
  \node[font=\tiny, text=Xc, anchor=south] at (0.75,4.02) {$Q$};
  \node[font=\tiny, text=Xc, anchor=south] at (1.75,4.02) {$x^6Q$};
  \node[font=\scriptsize, anchor=north] at (2,-0.05) {$24$};
  \node[font=\scriptsize, anchor=east] at (-0.05,2) {$24$};
  \end{tikzpicture}
  \ \longrightarrow\
  \begin{tikzpicture}[scale=0.55, baseline={([yshift=-0.6ex]cmid)}]
  \coordinate (cmid) at (0,2);
  \draw[black!70, line width=0.5pt] (0,0) rectangle (1,4);
  \pbcbox{0}{0}{1}{4}{0.5}{0.75}
  \node[font=\scriptsize, anchor=north] at (0.5,-0.05) {$6$};
  \node[font=\scriptsize, anchor=west] at (1.05,2) {$24$};
  \end{tikzpicture}
\end{equation}
A microscopic version of Eq.~\eqref{eq:collapse} is shown in Appendix~\ref{app:collapse}.

To show that any operator on the $6\times12r$ torus coming from a logical operator
$\mathcal{L}$ with $\Phi_{\mathrm h}(\mathcal{L})\notin(1+x^6)\mathcal{A}$ has weight at least $12r$, we can again build
the transfer graph, find a feasible potential, and in this way show that any such operator must have weight at least
$12r$.  The width-$6$ transfer graph has $2^{18}=262{,}144$ states, which is computationally feasible.  This works even though the gross code has a cheating operator of weight $6$ on the $12\times12$ cylinder; see
Appendix~\ref{app:gross-cheat}. In summary, we have shown so far that any operator $\mathcal{L}$ on the $12r \times 12r$ torus with $\Phi_{\mathrm h}(\mathcal{L}) \notin ( x^6 + 1 )\mathcal{A}$ has weight at least $12r$.

\textit{Case 2: ---} We finally have to bound the weight of logical operators $\mathcal{L}$ with $\Phi_{\mathrm h}(\mathcal{L})\neq0$ for which $\Phi_{\mathrm h}$ vanishes after introducing the periodicity $x^6+1$, i.e., those with $\Phi_{\mathrm h}(\mathcal{L})\in(1+x^6)\mathcal{A}$.

For this, we take the $12r \times 12r$ torus and introduce the periodicity $x^{12} = 1$. Then, we cut this $12 \times 12r$ torus into $r$ cylinders of size $12\times12$, similar to Eq.~\eqref{eq:cylinders}. If we can bound the weight of the operators on the $12\times 12$ cylinders, we are done.

Take any operator $P$ on a $12\times12$ cylinder (with periodic
boundaries in the horizontal direction).  If we can find two nonempty operators $P_1$ and $P_2$
such that $P$ is the disjoint union of $P_1$ and $P_2$, and $P_1$ and
$P_2$ commute with all stabilizers completely contained in the cylinder, we say that $P$ \textit{splits}.  If
$P$ does not split, we call it \textit{irreducible}.  Clearly, by recursively splitting, we see that any such
operator $P$ splits into a collection of irreducible operators $P_i$.  This decomposition may not be
unique.

We now bound the weight of $P$ by using a branching algorithm. The algorithm is illustrated in Figure~\ref{fig:branch}.  For any anyon that is a multiple of $x^6+1$ and would vanish (there are
three nonzero such anyon classes), we rule out that there is an operator of weight $<12$ carrying it to the top.  For
that, we assume without loss of generality that the operator $P$ doing so is supported on one of the qubits in a fixed column of horizontal and vertical qubits.

A qubit in the support of $P$ gives rise to anticommuting stabilizers completely contained in the cylinder, and for each of these, there needs to
be another qubit in the support of this stabilizer that is also in the support of $P$.  We pick one such
stabilizer and, for each other qubit in its support, we create a branch.  Then we apply this procedure recursively.
Whenever a branch reaches weight $12$, we stop it, since it will not lead to a logical operator of weight less than
$12$.  Whenever an operator in a branch commutes with all stabilizers fully supported inside the cylinder, we stop and record the result.

Our branching algorithm finds (up to shifting) all irreducible operators of weight less than $12$ commuting with all
stabilizers within the cylinder.  Indeed, any such operator $P$ has support in this fixed column after shifting it appropriately.  It is clear that by choosing one qubit after another in the support of $P$ (in
the right order), the branching algorithm constructs $P$.  Importantly, since $P$ is irreducible, the branching algorithm will not stop early.

The branching algorithm does not find any operator of weight less than $12$ giving rise to a nonzero anyon in $(1+x^6)\mathcal{A}$.  More generally, all operators it finds that give rise to nonzero anyons have weight at least $6$.  For
an operator with a nonzero anyon in $(1+x^6)\mathcal{A}$, one of the following must be true: either it is irreducible
(hence of weight at least $12$), or it splits.  In the latter case, after discarding the pieces that carry no anyon,
either a single irreducible piece carries the anyon (and has weight at least $12$), or the operator splits into at least
$2$ operators carrying nonzero anyons, each of weight at least $6$.  In total, any such operator has weight at least
$12$.

This, after all, shows that the gross code stabilizers on a $12r\times12r$ torus give rise to a code with distance
$12r$.

\section*{Discussion and further directions}

The parameters $[[288r^2,16,12r]]$ of the gross code on a $12r\times12r$ torus were stated in Ref.~\cite{liang2024operator} without proof; here, we prove them.

Our method is limited to tori whose side lengths are multiples of the perfect torus size, and to cases where a feasible potential exists. Moreover, for some codes we have to start from a multiple $N$ of the perfect torus size, so that we obtain the distance only on $rN\times rN$ tori, and for some codes we only obtain a lower bound; see the tables in the appendices. A possible way forward is to extend it to cases beyond these.

We think that our method should also apply to BB codes on twisted tori~\cite{liang2025generalized}.

It would be great to find some modified version studying circuit-level distances of BB codes or codes with similar structure~\cite{steffan2025tile,breuckmann2025logical,liang2025planar,choe2026barbell,gu2026nearest,nixon2026vine,zhou2026bunny}.

The code for this project is available upon reasonable request.

\section*{Acknowledgments}
We thank Nikolas P. Breuckmann, Jens Niklas Eberhardt, Francisco Revson Fernandes Pereira, Pedro Parrado-Rodr{\'i}guez, Yu-An Chen, and Zijian Liang for helpful discussions.

\section*{AI statement}
We came up with the proof idea using the transfer graph already two years ago when we were studying~\cite{haah2016algebraic}. We also noticed that the gross code admits a ``cheating operator'' back then. Recently, with the help of Claude Opus 5.5~\cite{claude}, we developed the trick using the feasible potential as well as the approach for handling the gross code despite its transfer graph being too big on a $12\times 12$ torus, and we identified the examples where our initial proof strategy works. The structuring and writing of the document was done by hand by VS after interacting with Claude. The figures and tables were created with the assistance of Claude. We take full responsibility for this manuscript.

\bibliographystyle{apsrev4-2}
\bibliography{refs}

\clearpage
\onecolumngrid
\raggedbottom
\appendix
\setcounter{secnumdepth}{1}

\section{Microscopic picture of $\Phi_{\mathrm h}$}\label{app:flux}

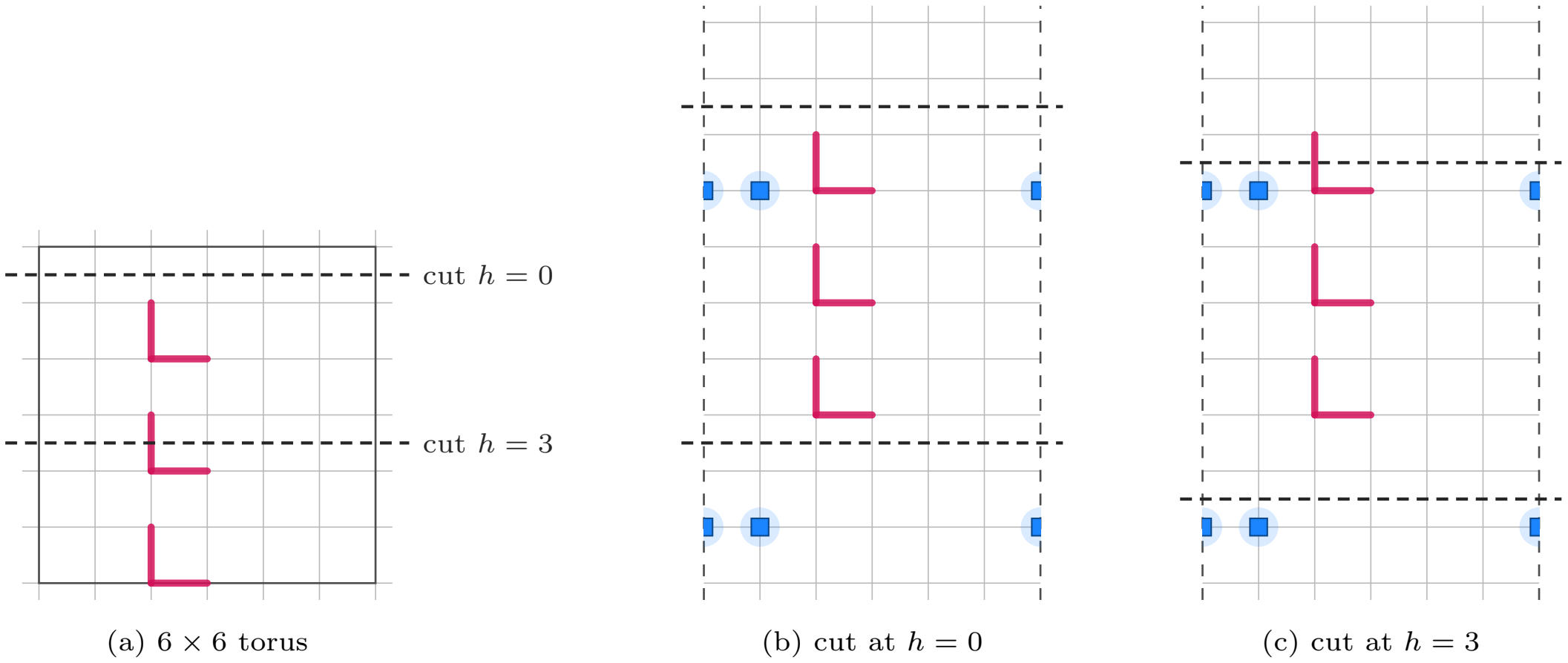
\begin{figure}[H]
\centering
\begin{tikzpicture}[scale=0.5]
\foreach \i in {0,...,6} \draw[latt] (\i,-0.3) -- (\i,6.3);
\foreach \j in {0,...,6} \draw[latt] (-0.3,\j) -- (6.3,\j);
\draw[black!70, line width=0.5pt] (0,0) rectangle (6,6);
\draw[xop] (2,0)--(2,1);
\draw[xop] (2,2)--(2,3);
\draw[xop] (2,4)--(2,5);
\draw[xop] (2,0)--(3,0);
\draw[xop] (2,2)--(3,2);
\draw[xop] (2,4)--(3,4);
\draw[cutl] (-0.6,5.5) -- (6.6,5.5) node[right,lbl] {cut $h=0$};
\draw[cutl] (-0.6,2.5) -- (6.6,2.5) node[right,lbl] {cut $h=3$};
\node[lbl, anchor=north] at (3,-0.6) {(a) $6\times6$ torus};
\end{tikzpicture}
\hspace{0.8cm}
\begin{tikzpicture}[scale=0.5]
\foreach \i in {1,...,5} \draw[latt] (\i,-3.3) -- (\i,7.3);
\foreach \j in {-3,...,7} \draw[latt] (0,\j) -- (6,\j);
\draw[black!70, dashed, line width=0.5pt] (0,-3.3) -- (0,7.3); \draw[black!70, dashed, line width=0.5pt] (6,-3.3) -- (6,7.3);
\begin{scope}\clip (0,-3.3) rectangle (6,7.3);
\anyonat{(-6,-2)}
\anyonat{(0,-2)}
\anyonat{(6,-2)}
\anyonat{(-6,4)}
\anyonat{(0,4)}
\anyonat{(6,4)}
\anyonat{(-5,-2)}
\anyonat{(1,-2)}
\anyonat{(7,-2)}
\anyonat{(-5,4)}
\anyonat{(1,4)}
\anyonat{(7,4)}
\end{scope}
\draw[xop] (2,0)--(2,1);
\draw[xop] (2,2)--(2,3);
\draw[xop] (2,4)--(2,5);
\draw[xop] (2,0)--(3,0);
\draw[xop] (2,2)--(3,2);
\draw[xop] (2,4)--(3,4);
\draw[cutl] (-0.4,-0.5) -- (6.4,-0.5); \draw[cutl] (-0.4,5.5) -- (6.4,5.5);
\node[lbl, anchor=north] at (3,-3.6) {(b) cut at $h=0$};
\end{tikzpicture}
\hspace{0.8cm}
\begin{tikzpicture}[scale=0.5]
\foreach \i in {1,...,5} \draw[latt] (\i,0.7) -- (\i,11.3);
\foreach \j in {1,...,11} \draw[latt] (0,\j) -- (6,\j);
\draw[black!70, dashed, line width=0.5pt] (0,0.7) -- (0,11.3); \draw[black!70, dashed, line width=0.5pt] (6,0.7) -- (6,11.3);
\begin{scope}\clip (0,0.7) rectangle (6,11.3);
\anyonat{(-6,2)}
\anyonat{(0,2)}
\anyonat{(6,2)}
\anyonat{(-6,8)}
\anyonat{(0,8)}
\anyonat{(6,8)}
\anyonat{(-5,2)}
\anyonat{(1,2)}
\anyonat{(7,2)}
\anyonat{(-5,8)}
\anyonat{(1,8)}
\anyonat{(7,8)}
\end{scope}
\draw[xop] (2,6)--(2,7);
\draw[xop] (2,8)--(2,9);
\draw[xop] (2,4)--(2,5);
\draw[xop] (2,6)--(3,6);
\draw[xop] (2,8)--(3,8);
\draw[xop] (2,4)--(3,4);
\draw[cutl] (-0.4,2.5) -- (6.4,2.5); \draw[cutl] (-0.4,8.5) -- (6.4,8.5);
\node[lbl, anchor=north] at (3,0.4) {(c) cut at $h=3$};
\end{tikzpicture}
\caption{$\Phi_{\mathrm h}$ of a logical operator for the code in Eq.~\eqref{eq:ex-tiles} on the $6\times6$ torus.
(a) A weight-$6$ logical operator (red) and two horizontal cuts (dashed).  (b), (c) The torus cut open at height $h=0$
and $h=3$: the operator, lifted to the cylinder, excites the $Z$-stabilizers marked by blue squares.
The anyons in (b) and (c) differ, but only by $\varepsilon$ of the operator between the two cuts.}
\label{fig:fluxcut}
\end{figure}

Figure~\ref{fig:fluxcut} shows $\Phi_{\mathrm h}$ microscopically for the code in Eq.~\eqref{eq:ex-tiles} on
the $6\times6$ torus.  The red edges in (a) form a logical operator $\mathcal{L}$ of weight $6$ that crosses every
horizontal cut.  Cutting the torus open at height $h$ and unrolling it gives a cylinder, periodic in the horizontal
direction and open in the vertical direction, on which $\mathcal{L}$ is no longer closed: it excites the $Z$-stabilizers marked
in blue in (b) and (c), at the two ends of the cylinder.  The anyon at the upper end is the anyon at the lower end
shifted by $y^6$, i.e., the same anyon class.  Cutting at a different height changes the anyon, but only by
$\varepsilon$ of the part of $\mathcal{L}$ between the two cuts, so the class $\Phi_{\mathrm h}(\mathcal{L})$ does not
depend on where we cut.

Equation~\eqref{eq:cut-micro} shows microscopically how we cut a torus into cylinders, for a torus of size $3\times9$ that is cut into three cylinders of size $3\times3$. Each cylinder consists of the horizontal edges in three consecutive rows together with the vertical edges directly above them; the edges of the three cylinders are drawn solid, dashed, and dotted, respectively.
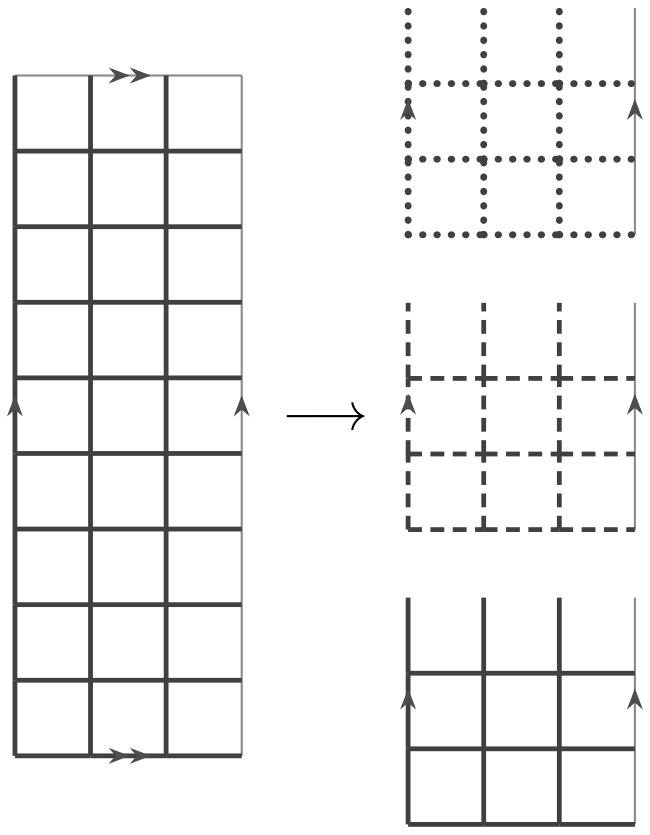
\begin{equation}\label{eq:cut-micro}
\begin{tikzpicture}[scale=0.5, baseline={([yshift=-0.6ex]current bounding box.center)},
  cedge/.style={black!75, line width=0.9pt}]
  \draw[black!45, line width=0.4pt] (3,0) -- (3,9) (0,9) -- (3,9);
  \foreach \j in {0,...,8} \foreach \i in {0,1,2} {\draw[cedge] (\i,\j) -- (\i+1,\j); \draw[cedge] (\i,\j) -- (\i,\j+1);}
  \pbcbox{0}{0}{3}{9}{0.53}{0.6}
\end{tikzpicture}
\ \longrightarrow\
\begin{tikzpicture}[scale=0.5, baseline={([yshift=-0.6ex]current bounding box.center)},
  cedge/.style={black!75, line width=0.9pt},
  cdash/.style={black!75, line width=0.9pt, dash pattern=on 2.6pt off 1.6pt},
  cdot/.style={black!75, line width=1.3pt, line cap=round, dash pattern=on 0pt off 2.6pt}]
  \foreach \c/\sty in {0/cedge,1/cdash,2/cdot} {
    \begin{scope}[yshift=\c*3.9cm]
    \draw[black!45, line width=0.4pt] (3,0) -- (3,3);
    \foreach \j in {0,1,2} \foreach \i in {0,1,2} {\draw[\sty] (\i,\j) -- (\i+1,\j); \draw[\sty] (\i,\j) -- (\i,\j+1);}
    \pbcsides{0}{0}{3}{3}{0.6}
    \end{scope}}
\end{tikzpicture}
\end{equation}

\section{Transfer graph}\label{app:transfer}

Eq.~\eqref{eq:h2graph} shows the transfer graph of the code in Eq.~\eqref{eq:ex-tiles} on a cylinder of width $2$.  This
width is for illustration only: $x^2+1\notin\langle f,g\rangle$, but the graph is small enough to be drawn completely.
Each vertex is an anyon pattern in $B-1=2$ rows of width $2$ with nonzero anyon class (filled squares are excited
$Z$-stabilizers, empty squares are not excited), and the line style of each edge indicates its weight (see the legend).  On the right, we show for
the two highlighted edges (a) and (b) a Pauli operator of minimal weight realizing them: it is supported in the row
directly above $\tau$ (light red: all qubits available in this row), cancels the lower row of $\tau$ and produces
$\tau'$ one row higher.  On this narrow cylinder, there is no feasible potential: the graph contains closed walks of length $6$
and weight $4$.
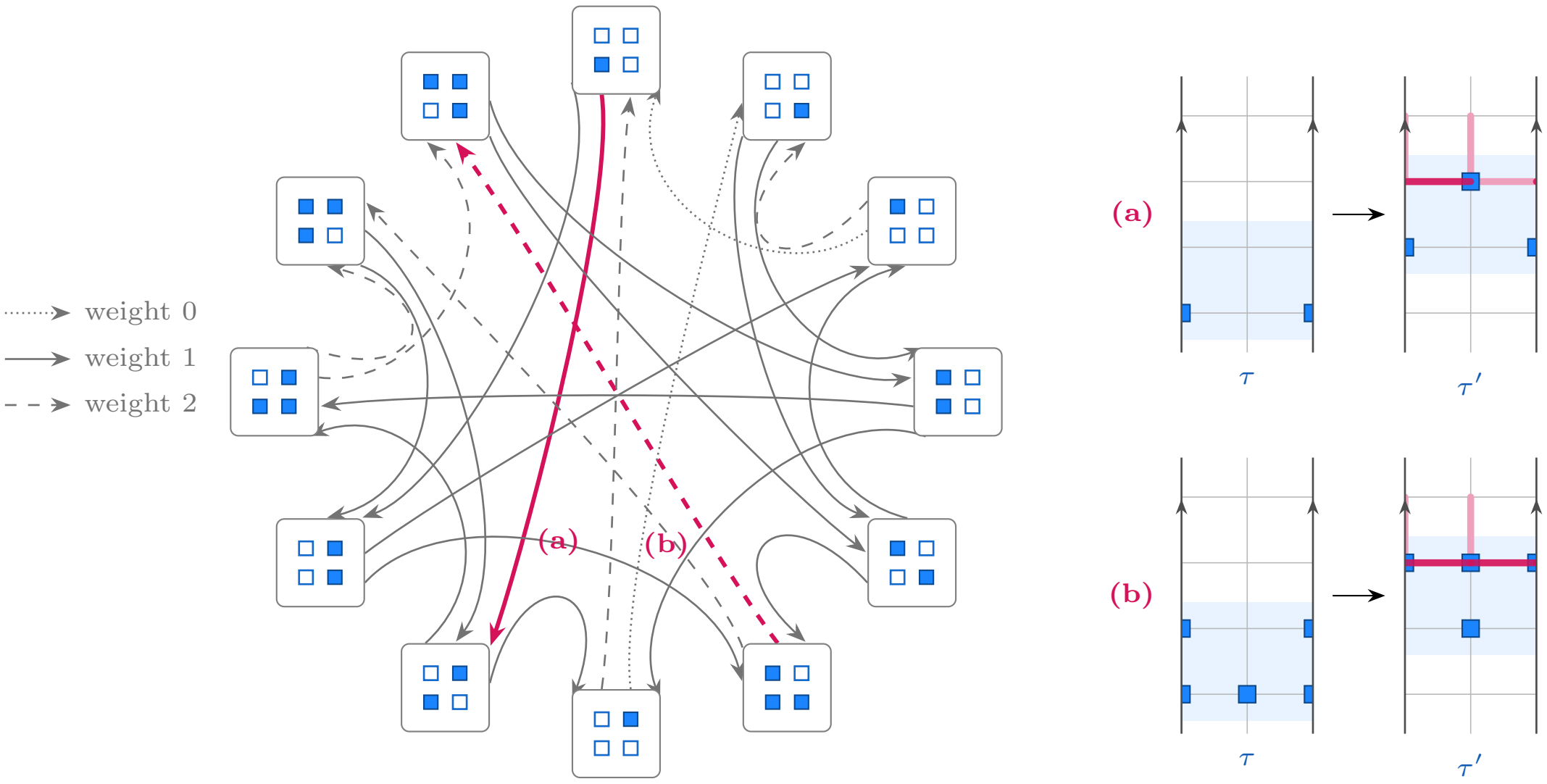
\begin{equation}\label{eq:h2graph}
  \vcenter{\hbox{\input{fig_h2graph}}}
\end{equation}

\section{Bellman--Ford algorithm}\label{app:bellman}

We explain how a feasible potential can be found using the example graph of Eq.~\eqref{eq:potential-example}.  As a first step, change all edge weights by subtracting 1, that is, $w \mapsto w-1$:
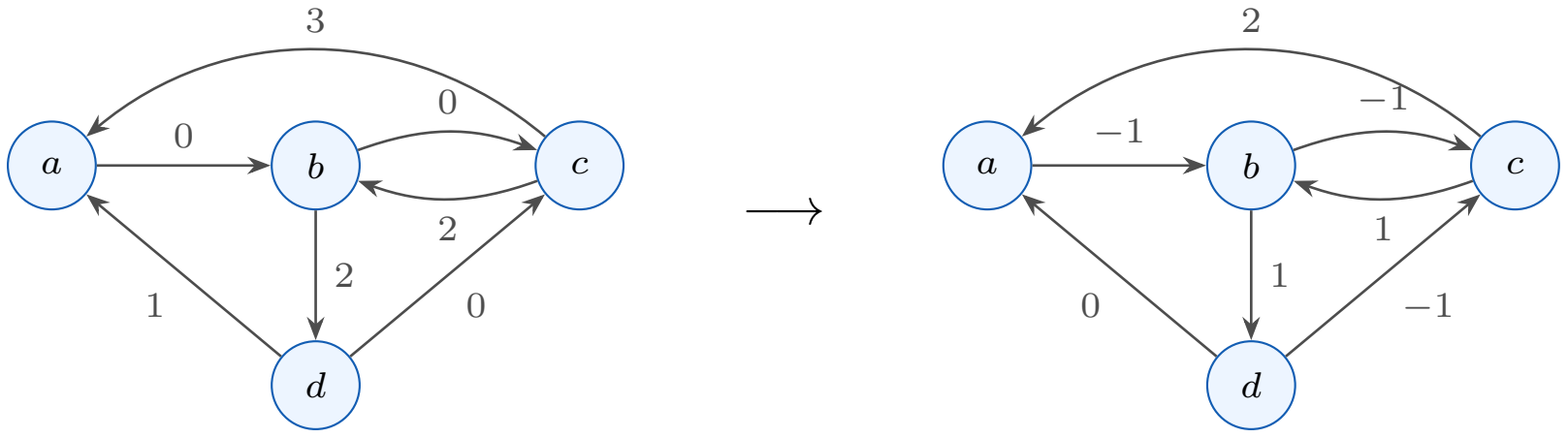
\begin{equation}\label{eq:bf-weights}
  \bfgraph{0}{0}{2}{3}{2}{1}{0}{}
  \qquad\longrightarrow\qquad
  \bfgraph{-1}{-1}{1}{2}{1}{0}{-1}{}
\end{equation}

Next, we introduce an artificial vertex $s$ that has edges of weight 0 to each vertex in the graph.
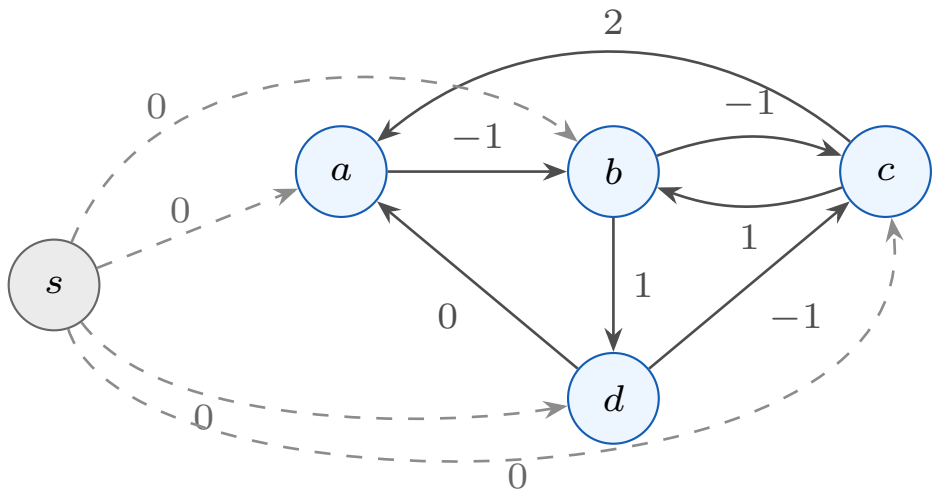
\begin{equation}\label{eq:bf-source}
  \bfgraph{-1}{-1}{1}{2}{1}{0}{-1}{\begin{scope}[s/.style={circle, draw=black!60, fill=black!8, minimum size=0.6cm, inner sep=0pt, font=\scriptsize},
      zz/.style={->, black!45, line width=0.5pt, dashed}]
    \node[s] (s) at (-1.9,-0.75) {$s$};
    \draw[zz] (s) -- node[above left, text=black!60, inner sep=1pt]{$0$} (a);
    \draw[zz] (s) .. controls (-1.2,0.95) and (0.9,0.75) .. node[pos=0.25, above left, text=black!60, inner sep=1pt]{$0$} (b);
    \draw[zz] (s) .. controls (-1.2,-1.7) and (0.6,-1.7) .. node[pos=0.35, below left, text=black!60, inner sep=1pt]{$0$} (d);
    \draw[zz] (s) .. controls (-1.4,-2.3) and (3.9,-2.3) .. node[pos=0.5, below, text=black!60, inner sep=1pt]{$0$} (c);
    \end{scope}}
\end{equation}

Let $\psi(\tau)$ be the minimal modified weight of a path from $s$ to $\tau$. If a vertex can be reached from a cycle of negative weight, this quantity is $-\infty$. Since a shortest path to $\tau$ followed by the edge $\tau\to\tau'$ is a path to $\tau'$, $\psi$ satisfies Eq.~\eqref{eq:potential} whenever it is finite. In other words, there exists a feasible potential whenever this graph has no cycle of negative weight.
It is also clear that any closed walk of length $n$ in the original graph has weight at least $n$ if and only if there are no cycles of negative weight in the modified graph.

The Bellman--Ford algorithm~\cite{ford1956network,bellman1958routing} is an efficient algorithm that finds a finite $\psi$ if it exists or concludes that it does not exist. It starts by setting $\psi (s) = 0$ and $\psi \equiv \infty$ on all other vertices. Then, it updates in each round 
\begin{equation}
  \psi(\tau')\leftarrow\min\bigl(\psi(\tau'),\psi(\tau)+w(\tau\to\tau')-1\bigr)
\end{equation}
for all edges $\tau\to\tau'$. If a full round leaves the values of $\psi$ unchanged, we have found a feasible potential. However, if in round $|V| + 1$ an update still happens, there must be a cycle of negative weight: In fact, if there is still an update for $\psi(\tau'')$ that means that there is an edge from some vertex $\tau'$ to $\tau''$. Importantly, the value of $\psi(\tau')$ must have changed in the round before (via some update from a vertex $\tau$). This must have happened throughout all of the $|V| + 1$ rounds. Using the pigeonhole principle, we can see that one vertex must have occurred twice, that is, the chain of updates contains a cycle. This cycle has negative weight: after $k$ rounds, $\psi(\tau)$ is the minimal weight of a path from $s$ to $\tau$ with at most $k$ edges, so an update in round $|V|+1$ means that the minimal-weight path with at most $|V|+1$ edges is lighter than every path with at most $|V|$ edges.  Removing the cycle from this path gives a path with fewer edges, which therefore cannot be lighter; hence the removed cycle has negative weight. 

In our example, the steps are:
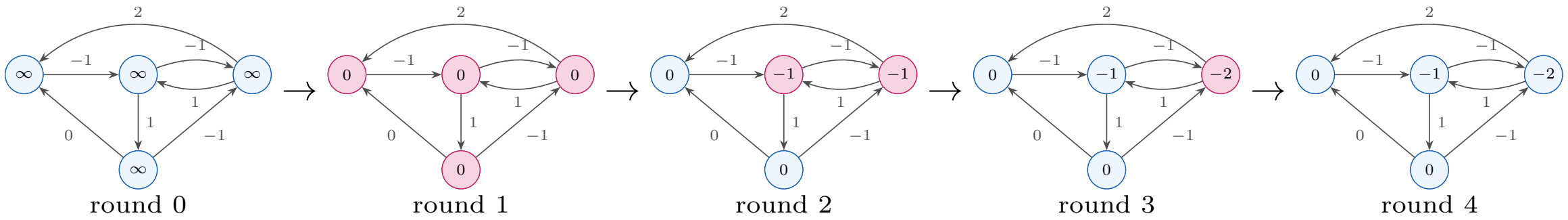
\begin{equation}\label{eq:bf-rounds}
  \underset{\text{round }0}{\scalebox{0.62}{\bfgraph{-1}{-1}{1}{2}{1}{0}{-1}{\node[v] at (a) {$\infty$};\node[v] at (b) {$\infty$};\node[v] at (c) {$\infty$};\node[v] at (d) {$\infty$};}}}
  \to
  \underset{\text{round }1}{\scalebox{0.62}{\bfgraph{-1}{-1}{1}{2}{1}{0}{-1}{\node[v, fill=Xc!18, draw=Xc] at (a) {$0$};\node[v, fill=Xc!18, draw=Xc] at (b) {$0$};\node[v, fill=Xc!18, draw=Xc] at (c) {$0$};\node[v, fill=Xc!18, draw=Xc] at (d) {$0$};}}}
  \to
  \underset{\text{round }2}{\scalebox{0.62}{\bfgraph{-1}{-1}{1}{2}{1}{0}{-1}{\node[v] at (a) {$0$};\node[v, fill=Xc!18, draw=Xc] at (b) {$-1$};\node[v, fill=Xc!18, draw=Xc] at (c) {$-1$};\node[v] at (d) {$0$};}}}
  \to
  \underset{\text{round }3}{\scalebox{0.62}{\bfgraph{-1}{-1}{1}{2}{1}{0}{-1}{\node[v] at (a) {$0$};\node[v] at (b) {$-1$};\node[v, fill=Xc!18, draw=Xc] at (c) {$-2$};\node[v] at (d) {$0$};}}}
  \to
  \underset{\text{round }4}{\scalebox{0.62}{\bfgraph{-1}{-1}{1}{2}{1}{0}{-1}{\node[v] at (a) {$0$};\node[v] at (b) {$-1$};\node[v] at (c) {$-2$};\node[v] at (d) {$0$};}}}
\end{equation}
Here, each vertex shows the current value of $\psi$ (highlighted if it changed in this round), and each round uses the
values of the previous round; in round $0$, only $\psi(s)=0$ is finite.  In round $4$, nothing changes anymore, and $\psi=(0,-1,-2,0)$ is the feasible potential
of Eq.~\eqref{eq:potential-example}.

For our transfer graphs, the algorithm stabilizes after a few rounds ($4$ for the codes of
Eqs.~\eqref{eq:ex-tiles} and~\eqref{eq:cA-tiles}, about $20$ for the width-$6$ graph of the gross code).

In general, since each round costs $O(|E|)$, we see that one can find out if there is a feasible potential in $O(|E|\cdot |V|)$ steps.

\section{Microscopic picture of the collapse}\label{app:collapse}

\begin{figure}[H]
\centering
\begin{tikzpicture}[scale=0.22]
\foreach \i in {0,...,24} \draw[latt] (\i,-0.3) -- (\i,24.3);
\foreach \j in {0,...,24} \draw[latt] (-0.3,\j) -- (24.3,\j);
\foreach \i in {6,12,18} \draw[cutl] (\i,-0.6) -- (\i,24.6);
\draw[black!70, line width=0.5pt] (0,0) rectangle (24,24);
\draw[xop] (2,0)--(3,0);
\draw[xop] (2,1)--(3,1);
\draw[xop] (2,4)--(3,4);
\draw[xop] (2,9)--(3,9);
\draw[xop] (2,12)--(3,12);
\draw[xop] (2,13)--(3,13);
\draw[xop] (2,16)--(3,16);
\draw[xop] (2,21)--(3,21);
\draw[xop] (3,0)--(4,0);
\draw[xop] (3,1)--(4,1);
\draw[xop] (3,2)--(4,2);
\draw[xop] (3,4)--(4,4);
\draw[xop] (3,5)--(4,5);
\draw[xop] (3,6)--(4,6);
\draw[xop] (3,12)--(4,12);
\draw[xop] (3,13)--(4,13);
\draw[xop] (3,14)--(4,14);
\draw[xop] (3,16)--(4,16);
\draw[xop] (3,17)--(4,17);
\draw[xop] (3,18)--(4,18);
\draw[xop] (4,2)--(5,2);
\draw[xop] (4,3)--(5,3);
\draw[xop] (4,6)--(5,6);
\draw[xop] (4,11)--(5,11);
\draw[xop] (4,14)--(5,14);
\draw[xop] (4,15)--(5,15);
\draw[xop] (4,18)--(5,18);
\draw[xop] (4,23)--(5,23);
\draw[xop] (8,0)--(9,0);
\draw[xop] (8,1)--(9,1);
\draw[xop] (8,4)--(9,4);
\draw[xop] (8,9)--(9,9);
\draw[xop] (8,12)--(9,12);
\draw[xop] (8,13)--(9,13);
\draw[xop] (8,16)--(9,16);
\draw[xop] (8,21)--(9,21);
\draw[xop] (9,0)--(10,0);
\draw[xop] (9,1)--(10,1);
\draw[xop] (9,2)--(10,2);
\draw[xop] (9,4)--(10,4);
\draw[xop] (9,5)--(10,5);
\draw[xop] (9,6)--(10,6);
\draw[xop] (9,12)--(10,12);
\draw[xop] (9,13)--(10,13);
\draw[xop] (9,14)--(10,14);
\draw[xop] (9,16)--(10,16);
\draw[xop] (9,17)--(10,17);
\draw[xop] (9,18)--(10,18);
\draw[xop] (10,2)--(11,2);
\draw[xop] (10,3)--(11,3);
\draw[xop] (10,6)--(11,6);
\draw[xop] (10,11)--(11,11);
\draw[xop] (10,14)--(11,14);
\draw[xop] (10,15)--(11,15);
\draw[xop] (10,18)--(11,18);
\draw[xop] (10,23)--(11,23);
\draw[xop] (2,0)--(2,1);
\draw[xop] (2,1)--(2,2);
\draw[xop] (2,3)--(2,4);
\draw[xop] (2,4)--(2,5);
\draw[xop] (2,5)--(2,6);
\draw[xop] (2,11)--(2,12);
\draw[xop] (2,12)--(2,13);
\draw[xop] (2,13)--(2,14);
\draw[xop] (2,15)--(2,16);
\draw[xop] (2,16)--(2,17);
\draw[xop] (2,17)--(2,18);
\draw[xop] (2,23)--(2,24);
\draw[xop] (3,2)--(3,3);
\draw[xop] (3,3)--(3,4);
\draw[xop] (3,6)--(3,7);
\draw[xop] (3,11)--(3,12);
\draw[xop] (3,14)--(3,15);
\draw[xop] (3,15)--(3,16);
\draw[xop] (3,18)--(3,19);
\draw[xop] (3,23)--(3,24);
\draw[xop] (8,0)--(8,1);
\draw[xop] (8,1)--(8,2);
\draw[xop] (8,3)--(8,4);
\draw[xop] (8,4)--(8,5);
\draw[xop] (8,5)--(8,6);
\draw[xop] (8,11)--(8,12);
\draw[xop] (8,12)--(8,13);
\draw[xop] (8,13)--(8,14);
\draw[xop] (8,15)--(8,16);
\draw[xop] (8,16)--(8,17);
\draw[xop] (8,17)--(8,18);
\draw[xop] (8,23)--(8,24);
\draw[xop] (9,2)--(9,3);
\draw[xop] (9,3)--(9,4);
\draw[xop] (9,6)--(9,7);
\draw[xop] (9,11)--(9,12);
\draw[xop] (9,14)--(9,15);
\draw[xop] (9,15)--(9,16);
\draw[xop] (9,18)--(9,19);
\draw[xop] (9,23)--(9,24);
\node[font=\scriptsize, anchor=north] at (12,-0.8) {$24\times24$};
\draw[-{Stealth[length=2mm]}] (25.5,12) -- (28.5,12);
\begin{scope}[shift={(30,0)}]
\foreach \i in {0,...,6} \draw[latt] (\i,-0.3) -- (\i,24.3);
\foreach \j in {0,...,24} \draw[latt] (-0.3,\j) -- (6.3,\j);
\draw[black!70, line width=0.5pt] (0,0) rectangle (6,24);
\node[font=\scriptsize, anchor=north] at (3,-0.8) {$6\times24$};
\end{scope}
\end{tikzpicture}
\caption{The operator $\mathcal{L}=(1+x^6)(1+y^{12})Q_v$ of weight $96$ for the gross code on the $24\times24$
torus, where $Q_v$ is a vertical string of weight $24$ with $\varepsilon(Q_v)=(1+y^{12})a$ for an anyon $a$.  It is a nontrivial
logical operator, but introducing the periodicity $x^6+1$ maps it to zero on the $6\times24$ torus.}
\end{figure}
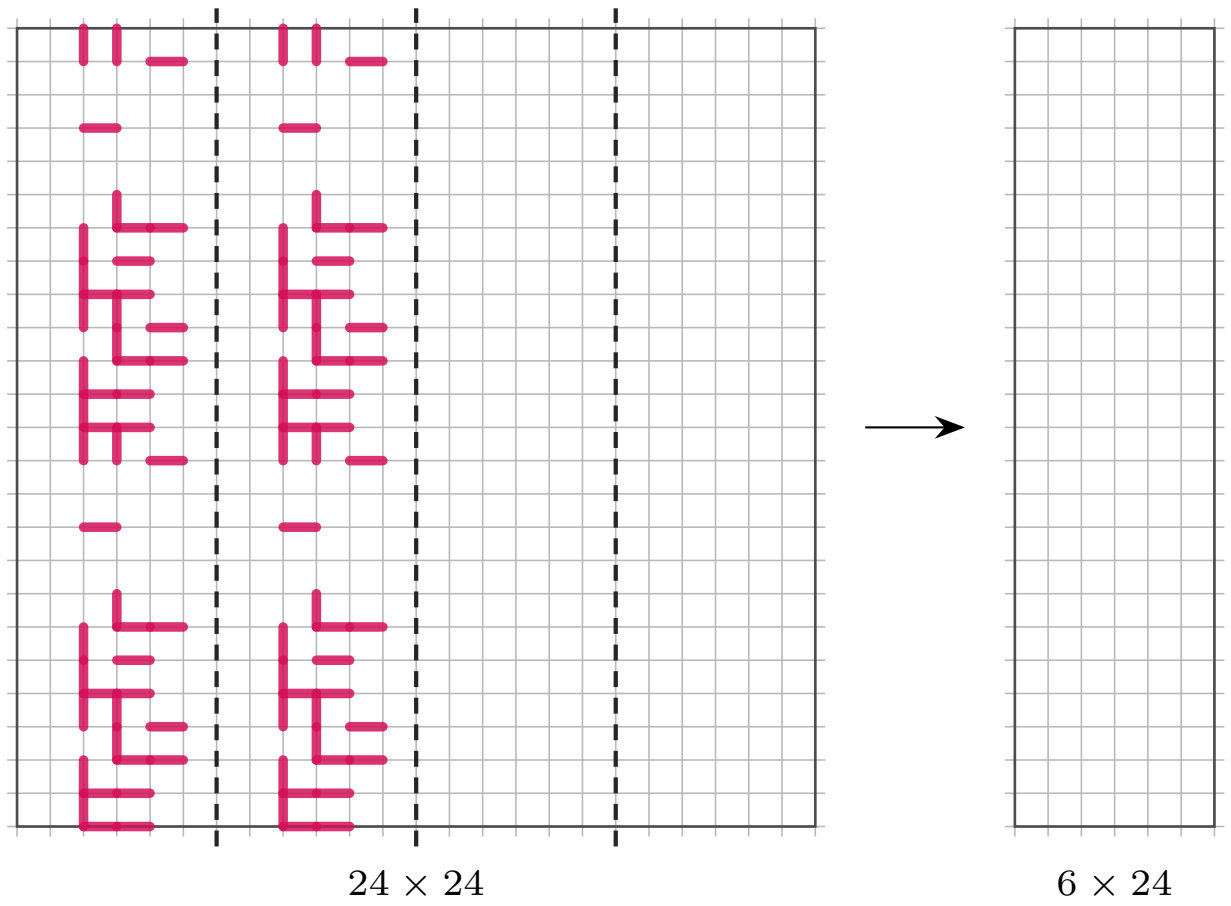

\section{A cheating operator for the gross code}\label{app:gross-cheat}

The gross code stabilizers admit a weight-$6$ operator on a $12\times12$ cylinder carrying anyons from the bottom to the
top:
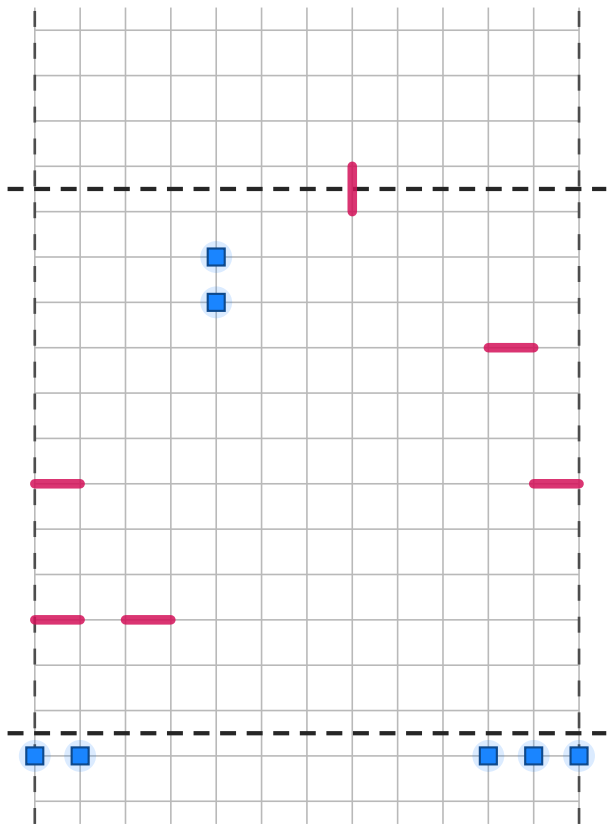
\begin{equation}\label{eq:gross-cheat}
  \begin{tikzpicture}[scale=0.3, baseline={([yshift=-0.6ex]current bounding box.center)}, anyon/.append style={minimum size=3.2pt}, anyonh/.append style={minimum size=6pt}]
  \begin{scope}\clip (0,-2.5) rectangle (12,15.5);
  \foreach \i in {0,...,12} \draw[latt] (\i,-2.5) -- (\i,15.5);
  \foreach \j in {-2,...,15} \draw[latt] (0,\j) -- (12,\j);
  \end{scope}
  \draw[black!70, dashed, line width=0.5pt] (0,-2.5) -- (0,15.5) (12,-2.5) -- (12,15.5);
  \draw[cutl] (-0.6,-0.5) -- (12.6,-0.5); \draw[cutl] (-0.6,11.5) -- (12.6,11.5);
  \draw[xop] (0,2)--(1,2); \draw[xop] (11,5)--(12,5); \draw[xop] (10,8)--(11,8); \draw[xop] (7,11)--(7,12); \draw[xop] (0,5)--(1,5); \draw[xop] (2,2)--(3,2);
  \anyonat{(10,-1)} \anyonat{(11,-1)} \anyonat{(0,-1)} \anyonat{(1,-1)} \anyonat{(4,9)} \anyonat{(4,10)} \anyonat{(12,-1)}
  \end{tikzpicture}
\end{equation}

We know that this operator borrows a lot of weight from the operators that have to be added in order to match
the top anyon back to the bottom anyon.  In fact, an operator that finishes Eq.~\eqref{eq:gross-cheat} into a logical
operator on a $12\times24$ torus (not necessarily of minimal weight; the transfer graph argument shows that at least
$18$ qubits have to be added) has weight $58$ and looks like this:
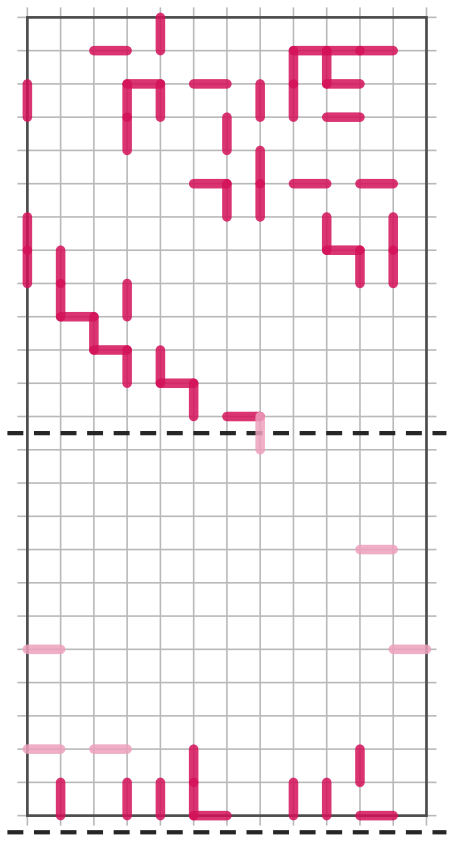
\begin{equation}\label{eq:finish}
\begin{tikzpicture}[tilepic=0.22]
\foreach \i in {0,...,12} \draw[latt] (\i,-0.3) -- (\i,24.3);
\foreach \j in {0,...,24} \draw[latt] (-0.3,\j) -- (12.3,\j);
\draw[black!70, line width=0.5pt] (0,0) rectangle (12,24);
\draw[cutl] (-0.6,-0.5) -- (12.6,-0.5); \draw[cutl] (-0.6,11.5) -- (12.6,11.5);
\draw[xop, Xc!40] (0,2)--(1,2);
\draw[xop, Xc!40] (0,5)--(1,5);
\draw[xop] (1,15)--(2,15);
\draw[xop, Xc!40] (2,2)--(3,2);
\draw[xop] (2,14)--(3,14);
\draw[xop] (2,23)--(3,23);
\draw[xop] (3,22)--(4,22);
\draw[xop] (4,13)--(5,13);
\draw[xop] (5,0)--(6,0);
\draw[xop] (5,19)--(6,19);
\draw[xop] (5,22)--(6,22);
\draw[xop] (6,12)--(7,12);
\draw[xop] (8,19)--(9,19);
\draw[xop] (8,23)--(9,23);
\draw[xop] (9,17)--(10,17);
\draw[xop] (9,21)--(10,21);
\draw[xop] (9,22)--(10,22);
\draw[xop] (9,23)--(10,23);
\draw[xop] (10,0)--(11,0);
\draw[xop, Xc!40] (10,8)--(11,8);
\draw[xop] (10,19)--(11,19);
\draw[xop] (10,23)--(11,23);
\draw[xop, Xc!40] (11,5)--(12,5);
\draw[xop] (0,16)--(0,17);
\draw[xop] (0,17)--(0,18);
\draw[xop] (0,21)--(0,22);
\draw[xop] (1,0)--(1,1);
\draw[xop] (1,15)--(1,16);
\draw[xop] (1,16)--(1,17);
\draw[xop] (2,14)--(2,15);
\draw[xop] (3,0)--(3,1);
\draw[xop] (3,13)--(3,14);
\draw[xop] (3,15)--(3,16);
\draw[xop] (3,20)--(3,21);
\draw[xop] (3,21)--(3,22);
\draw[xop] (4,0)--(4,1);
\draw[xop] (4,13)--(4,14);
\draw[xop] (4,21)--(4,22);
\draw[xop] (4,23)--(4,24);
\draw[xop] (5,0)--(5,1);
\draw[xop] (5,1)--(5,2);
\draw[xop] (5,12)--(5,13);
\draw[xop] (6,18)--(6,19);
\draw[xop] (6,20)--(6,21);
\draw[xop, Xc!40] (7,11)--(7,12);
\draw[xop] (7,18)--(7,19);
\draw[xop] (7,19)--(7,20);
\draw[xop] (7,21)--(7,22);
\draw[xop] (8,0)--(8,1);
\draw[xop] (8,21)--(8,22);
\draw[xop] (8,22)--(8,23);
\draw[xop] (9,0)--(9,1);
\draw[xop] (9,17)--(9,18);
\draw[xop] (9,22)--(9,23);
\draw[xop] (10,1)--(10,2);
\draw[xop] (10,16)--(10,17);
\draw[xop] (11,16)--(11,17);
\draw[xop] (11,17)--(11,18);
\end{tikzpicture}
\end{equation}

\section{Codes for Method 1: no cheating operator}\label{app:method1}

Table~\ref{tab:method1} lists the codes from our survey for which the simple reduction of the easy-case section works directly. The values of $\beta_{\mathrm h}$ and $\beta_{\mathrm v}$ were obtained by a branch-and-bound search for a minimum-weight operator carrying a nonzero anyon across the cylinder (taken as wide as the smallest square perfect torus), which remains feasible where the transfer graph is too large.

\begin{longtable}{cccc c}
\caption{Codes for which Method~1 works: on the perfect $N\times N$ torus, every operator carrying a nonzero anyon across an $N\times N$ cylinder obtained by horizontal (vertical) cuts, as for $\Phi_{\mathrm h}$ ($\Phi_{\mathrm v}$), has weight at least $\beta_{\mathrm h}$ ($\beta_{\mathrm v}$), and a string operator of weight $\beta r$ exists, $\beta=\min(\beta_{\mathrm h},\beta_{\mathrm v})$, so $d=\beta r$ on the $rN\times rN$ torus. Tiles in a $3\times3$ box.}\label{tab:method1}\\
\hline\hline
Tiles ($X$, $Z$) & $f$, $g$ & $\ell_*\times m_*$ & $N$; $\beta_{\mathrm h},\beta_{\mathrm v}$ & $[[n,k,d]]$\\
\hline
\endfirsthead
\hline\hline
Tiles ($X$, $Z$) & $f$, $g$ & $\ell_*\times m_*$ & $N$; $\beta_{\mathrm h},\beta_{\mathrm v}$ & $[[n,k,d]]$\\
\hline
\endhead
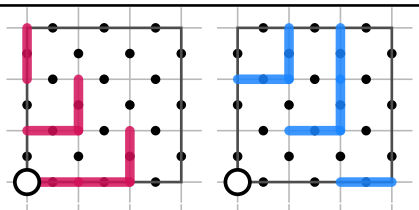
\begin{tikzpicture}[tilepic=0.34]\tilebox{3} \draw[xop] (0,0)--(1,0); \draw[xop] (0,1)--(1,1); \draw[xop] (1,0)--(2,0); \draw[xop] (0,2)--(0,3); \draw[xop] (1,1)--(1,2); \draw[xop] (2,0)--(2,1); \tileanch\end{tikzpicture}\;\begin{tikzpicture}[tilepic=0.34]\tilebox{3} \draw[zop] (2,0)--(3,0); \draw[zop] (1,1)--(2,1); \draw[zop] (0,2)--(1,2); \draw[zop] (2,2)--(2,3); \draw[zop] (2,1)--(2,2); \draw[zop] (1,2)--(1,3); \tileanch\end{tikzpicture} & \begin{tabular}[c]{@{}l@{}}$f=1+x+y$\\ $g=x^2+xy+y^2$\end{tabular} & $3\times3$ & $6;\ 4,4$ & $[[72r^2,4,4r]]$\\[1pt]
\begin{tikzpicture}[tilepic=0.34]\tilebox{3} \draw[xop] (0,0)--(1,0); \draw[xop] (0,1)--(1,1); \draw[xop] (0,2)--(1,2); \draw[xop] (0,0)--(0,1); \draw[xop] (0,1)--(0,2); \draw[xop] (1,0)--(1,1); \tileanch\end{tikzpicture}\;\begin{tikzpicture}[tilepic=0.34]\tilebox{3} \draw[zop] (2,2)--(3,2); \draw[zop] (2,1)--(3,1); \draw[zop] (1,2)--(2,2); \draw[zop] (2,2)--(2,3); \draw[zop] (2,1)--(2,2); \draw[zop] (2,0)--(2,1); \tileanch\end{tikzpicture} & \begin{tabular}[c]{@{}l@{}}$f=1+y+y^2$\\ $g=1+x+y$\end{tabular} & $3\times3$ & $6;\ 4,9$ & $[[72r^2,4,4r]]$\\[1pt]
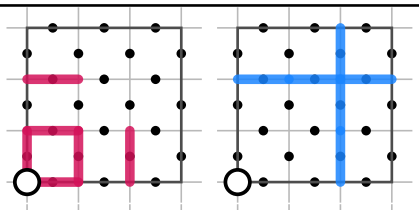
\begin{tikzpicture}[tilepic=0.34]\tilebox{3} \draw[xop] (0,0)--(1,0); \draw[xop] (0,1)--(1,1); \draw[xop] (0,2)--(1,2); \draw[xop] (0,0)--(0,1); \draw[xop] (1,0)--(1,1); \draw[xop] (2,0)--(2,1); \tileanch\end{tikzpicture}\;\begin{tikzpicture}[tilepic=0.34]\tilebox{3} \draw[zop] (2,2)--(3,2); \draw[zop] (1,2)--(2,2); \draw[zop] (0,2)--(1,2); \draw[zop] (2,2)--(2,3); \draw[zop] (2,1)--(2,2); \draw[zop] (2,0)--(2,1); \tileanch\end{tikzpicture} & \begin{tabular}[c]{@{}l@{}}$f=1+y+y^2$\\ $g=1+x+x^2$\end{tabular} & $3\times3$ & $6;\ 4,4$ & $[[72r^2,8,4r]]$\\[1pt]
\begin{tikzpicture}[tilepic=0.34]\tilebox{3} \draw[xop] (0,0)--(1,0); \draw[xop] (0,2)--(1,2); \draw[xop] (1,1)--(2,1); \draw[xop] (0,0)--(0,1); \draw[xop] (1,1)--(1,2); \draw[xop] (2,2)--(2,3); \tileanch\end{tikzpicture}\;\begin{tikzpicture}[tilepic=0.34]\tilebox{3} \draw[zop] (2,2)--(3,2); \draw[zop] (1,1)--(2,1); \draw[zop] (0,0)--(1,0); \draw[zop] (2,2)--(2,3); \draw[zop] (2,0)--(2,1); \draw[zop] (1,1)--(1,2); \tileanch\end{tikzpicture} & \begin{tabular}[c]{@{}l@{}}$f=1+xy+y^2$\\ $g=1+xy+x^2y^2$\end{tabular} & $2\times6$ & $6;\ 4,4$ & $[[72r^2,8,4r]]$\\[1pt]
\begin{tikzpicture}[tilepic=0.34]\tilebox{3} \draw[xop] (0,0)--(1,0); \draw[xop] (0,1)--(1,1); \draw[xop] (0,2)--(1,2); \draw[xop] (0,0)--(0,1); \draw[xop] (0,1)--(0,2); \draw[xop] (2,0)--(2,1); \tileanch\end{tikzpicture}\;\begin{tikzpicture}[tilepic=0.34]\tilebox{3} \draw[zop] (2,2)--(3,2); \draw[zop] (2,1)--(3,1); \draw[zop] (0,2)--(1,2); \draw[zop] (2,2)--(2,3); \draw[zop] (2,1)--(2,2); \draw[zop] (2,0)--(2,1); \tileanch\end{tikzpicture} & \begin{tabular}[c]{@{}l@{}}$f=1+y+y^2$\\ $g=1+y+x^2$\end{tabular} & $6\times3$ & $6;\ 4,5$ & $[[72r^2,8,4r]]$\\[1pt]
\begin{tikzpicture}[tilepic=0.34]\tilebox{3} \draw[xop] (0,0)--(1,0); \draw[xop] (0,2)--(1,2); \draw[xop] (1,1)--(2,1); \draw[xop] (0,1)--(0,2); \draw[xop] (1,0)--(1,1); \draw[xop] (1,2)--(1,3); \tileanch\end{tikzpicture}\;\begin{tikzpicture}[tilepic=0.34]\tilebox{3} \draw[zop] (2,1)--(3,1); \draw[zop] (1,2)--(2,2); \draw[zop] (1,0)--(2,0); \draw[zop] (2,2)--(2,3); \draw[zop] (2,0)--(2,1); \draw[zop] (1,1)--(1,2); \tileanch\end{tikzpicture} & \begin{tabular}[c]{@{}l@{}}$f=1+xy+y^2$\\ $g=x+y+xy^2$\end{tabular} & $2\times6$ & $6;\ 4,5$ & $[[72r^2,8,4r]]$\\[1pt]
\begin{tikzpicture}[tilepic=0.34]\tilebox{3} \draw[xop] (0,0)--(1,0); \draw[xop] (1,1)--(2,1); \draw[xop] (2,2)--(3,2); \draw[xop] (0,1)--(0,2); \draw[xop] (1,2)--(1,3); \draw[xop] (2,0)--(2,1); \tileanch\end{tikzpicture}\;\begin{tikzpicture}[tilepic=0.34]\tilebox{3} \draw[zop] (2,1)--(3,1); \draw[zop] (1,0)--(2,0); \draw[zop] (0,2)--(1,2); \draw[zop] (2,2)--(2,3); \draw[zop] (1,1)--(1,2); \draw[zop] (0,0)--(0,1); \tileanch\end{tikzpicture} & \begin{tabular}[c]{@{}l@{}}$f=1+xy+x^2y^2$\\ $g=y+x^2+xy^2$\end{tabular} & $3\times3$ & $6;\ 4,4$ & $[[72r^2,12,4r]]$\\[1pt]
\begin{tikzpicture}[tilepic=0.34]\tilebox{3} \draw[xop] (0,0)--(1,0); \draw[xop] (1,2)--(2,2); \draw[xop] (2,1)--(3,1); \draw[xop] (0,1)--(0,2); \draw[xop] (1,2)--(1,3); \draw[xop] (2,0)--(2,1); \tileanch\end{tikzpicture}\;\begin{tikzpicture}[tilepic=0.34]\tilebox{3} \draw[zop] (2,1)--(3,1); \draw[zop] (1,0)--(2,0); \draw[zop] (0,2)--(1,2); \draw[zop] (2,2)--(2,3); \draw[zop] (1,0)--(1,1); \draw[zop] (0,1)--(0,2); \tileanch\end{tikzpicture} & \begin{tabular}[c]{@{}l@{}}$f=1+x^2y+xy^2$\\ $g=y+x^2+xy^2$\end{tabular} & $6\times6$ & $6;\ 6,6$ & $[[72r^2,12,6r]]$\\[1pt]
\begin{tikzpicture}[tilepic=0.34]\tilebox{3} \draw[xop] (0,0)--(1,0); \draw[xop] (1,1)--(2,1); \draw[xop] (2,2)--(3,2); \draw[xop] (0,2)--(0,3); \draw[xop] (1,1)--(1,2); \draw[xop] (2,0)--(2,1); \tileanch\end{tikzpicture}\;\begin{tikzpicture}[tilepic=0.34]\tilebox{3} \draw[zop] (2,0)--(3,0); \draw[zop] (1,1)--(2,1); \draw[zop] (0,2)--(1,2); \draw[zop] (2,2)--(2,3); \draw[zop] (1,1)--(1,2); \draw[zop] (0,0)--(0,1); \tileanch\end{tikzpicture} & \begin{tabular}[c]{@{}l@{}}$f=1+xy+x^2y^2$\\ $g=x^2+xy+y^2$\end{tabular} & $6\times6$ & $6;\ 4,4$ & $[[72r^2,16,4r]]$\\[1pt]
\begin{tikzpicture}[tilepic=0.34]\tilebox{3} \draw[xop] (0,0)--(1,0); \draw[xop] (0,2)--(1,2); \draw[xop] (2,1)--(3,1); \draw[xop] (0,1)--(0,2); \draw[xop] (2,0)--(2,1); \draw[xop] (2,2)--(2,3); \tileanch\end{tikzpicture}\;\begin{tikzpicture}[tilepic=0.34]\tilebox{3} \draw[zop] (2,1)--(3,1); \draw[zop] (0,2)--(1,2); \draw[zop] (0,0)--(1,0); \draw[zop] (2,2)--(2,3); \draw[zop] (2,0)--(2,1); \draw[zop] (0,1)--(0,2); \tileanch\end{tikzpicture} & \begin{tabular}[c]{@{}l@{}}$f=1+y^2+x^2y$\\ $g=y+x^2+x^2y^2$\end{tabular} & $4\times6$ & $12;\ 8,6$ & $[[288r^2,16,6r]]$\\[1pt]
\begin{tikzpicture}[tilepic=0.34]\tilebox{3} \draw[xop] (0,0)--(1,0); \draw[xop] (0,1)--(1,1); \draw[xop] (2,2)--(3,2); \draw[xop] (0,2)--(0,3); \draw[xop] (2,0)--(2,1); \draw[xop] (2,1)--(2,2); \tileanch\end{tikzpicture}\;\begin{tikzpicture}[tilepic=0.34]\tilebox{3} \draw[zop] (2,0)--(3,0); \draw[zop] (0,2)--(1,2); \draw[zop] (0,1)--(1,1); \draw[zop] (2,2)--(2,3); \draw[zop] (2,1)--(2,2); \draw[zop] (0,0)--(0,1); \tileanch\end{tikzpicture} & \begin{tabular}[c]{@{}l@{}}$f=1+y+x^2y^2$\\ $g=x^2+y^2+x^2y$\end{tabular} & $4\times6$ & $12;\ 12,6$ & $[[288r^2,16,6r]]$\\[1pt]
\begin{tikzpicture}[tilepic=0.34]\tilebox{3} \draw[xop] (0,0)--(1,0); \draw[xop] (0,1)--(1,1); \draw[xop] (1,0)--(2,0); \draw[xop] (0,0)--(0,1); \draw[xop] (1,1)--(1,2); \draw[xop] (2,2)--(2,3); \tileanch\end{tikzpicture}\;\begin{tikzpicture}[tilepic=0.34]\tilebox{3} \draw[zop] (2,2)--(3,2); \draw[zop] (1,1)--(2,1); \draw[zop] (0,0)--(1,0); \draw[zop] (2,2)--(2,3); \draw[zop] (2,1)--(2,2); \draw[zop] (1,2)--(1,3); \tileanch\end{tikzpicture} & \begin{tabular}[c]{@{}l@{}}$f=1+x+y$\\ $g=1+xy+x^2y^2$\end{tabular} & $15\times15$ & $15;\ 10,10$ & $[[450r^2,8,10r]]$\\[1pt]
\begin{tikzpicture}[tilepic=0.34]\tilebox{3} \draw[xop] (0,0)--(1,0); \draw[xop] (0,1)--(1,1); \draw[xop] (0,2)--(1,2); \draw[xop] (0,0)--(0,1); \draw[xop] (1,0)--(1,1); \draw[xop] (2,1)--(2,2); \tileanch\end{tikzpicture}\;\begin{tikzpicture}[tilepic=0.34]\tilebox{3} \draw[zop] (2,2)--(3,2); \draw[zop] (1,2)--(2,2); \draw[zop] (0,1)--(1,1); \draw[zop] (2,2)--(2,3); \draw[zop] (2,1)--(2,2); \draw[zop] (2,0)--(2,1); \tileanch\end{tikzpicture} & \begin{tabular}[c]{@{}l@{}}$f=1+y+y^2$\\ $g=1+x+x^2y$\end{tabular} & $15\times3$ & $15;\ 10,16$ & $[[450r^2,8,10r]]$\\[1pt]
\begin{tikzpicture}[tilepic=0.34]\tilebox{3} \draw[xop] (0,0)--(1,0); \draw[xop] (0,1)--(1,1); \draw[xop] (1,2)--(2,2); \draw[xop] (0,2)--(0,3); \draw[xop] (1,1)--(1,2); \draw[xop] (2,0)--(2,1); \tileanch\end{tikzpicture}\;\begin{tikzpicture}[tilepic=0.34]\tilebox{3} \draw[zop] (2,0)--(3,0); \draw[zop] (1,1)--(2,1); \draw[zop] (0,2)--(1,2); \draw[zop] (2,2)--(2,3); \draw[zop] (2,1)--(2,2); \draw[zop] (1,0)--(1,1); \tileanch\end{tikzpicture} & \begin{tabular}[c]{@{}l@{}}$f=1+y+xy^2$\\ $g=x^2+xy+y^2$\end{tabular} & $15\times15$ & $15;\ 10,10$ & $[[450r^2,12,10r]]$\\[1pt]
\hline\hline
\end{longtable}
\begin{longtable}{cccc c}
\caption{Continuation of Table~\ref{tab:method1}: Tiles in a $4\times4$ box.}\label{tab:method1b}\\
\hline\hline
Tiles ($X$, $Z$) & $f$, $g$ & $\ell_*\times m_*$ & $N$; $\beta_{\mathrm h},\beta_{\mathrm v}$ & $[[n,k,d]]$\\
\hline
\endfirsthead
\hline\hline
Tiles ($X$, $Z$) & $f$, $g$ & $\ell_*\times m_*$ & $N$; $\beta_{\mathrm h},\beta_{\mathrm v}$ & $[[n,k,d]]$\\
\hline
\endhead
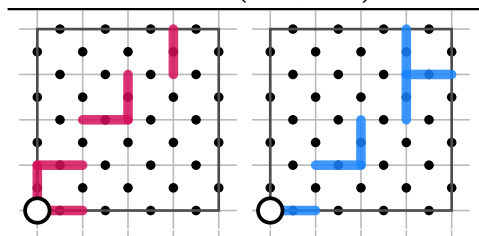
\begin{tikzpicture}[tilepic=0.3]\tilebox{4} \draw[xop] (0,0)--(1,0); \draw[xop] (0,1)--(1,1); \draw[xop] (1,2)--(2,2); \draw[xop] (0,0)--(0,1); \draw[xop] (2,2)--(2,3); \draw[xop] (3,3)--(3,4); \tileanch\end{tikzpicture}\;\begin{tikzpicture}[tilepic=0.3]\tilebox{4} \draw[zop] (3,3)--(4,3); \draw[zop] (1,1)--(2,1); \draw[zop] (0,0)--(1,0); \draw[zop] (3,3)--(3,4); \draw[zop] (3,2)--(3,3); \draw[zop] (2,1)--(2,2); \tileanch\end{tikzpicture} & \begin{tabular}[c]{@{}l@{}}$f=1+y+xy^2$\\ $g=1+x^2y^2+x^3y^3$\end{tabular} & $7\times7$ & $7;\ 4,4$ & $[[98r^2,6,4r]]$\\[1pt]
\begin{tikzpicture}[tilepic=0.3]\tilebox{4} \draw[xop] (0,0)--(1,0); \draw[xop] (0,1)--(1,1); \draw[xop] (0,3)--(1,3); \draw[xop] (0,0)--(0,1); \draw[xop] (0,1)--(0,2); \draw[xop] (1,1)--(1,2); \tileanch\end{tikzpicture}\;\begin{tikzpicture}[tilepic=0.3]\tilebox{4} \draw[zop] (3,3)--(4,3); \draw[zop] (3,2)--(4,2); \draw[zop] (2,2)--(3,2); \draw[zop] (3,3)--(3,4); \draw[zop] (3,2)--(3,3); \draw[zop] (3,0)--(3,1); \tileanch\end{tikzpicture} & \begin{tabular}[c]{@{}l@{}}$f=1+y+y^3$\\ $g=1+y+xy$\end{tabular} & $7\times7$ & $7;\ 4,9$ & $[[98r^2,6,4r]]$\\[1pt]
\begin{tikzpicture}[tilepic=0.3]\tilebox{4} \draw[xop] (0,0)--(1,0); \draw[xop] (0,1)--(1,1); \draw[xop] (1,0)--(2,0); \draw[xop] (0,0)--(0,1); \draw[xop] (1,1)--(1,2); \draw[xop] (3,3)--(3,4); \tileanch\end{tikzpicture}\;\begin{tikzpicture}[tilepic=0.3]\tilebox{4} \draw[zop] (3,3)--(4,3); \draw[zop] (2,2)--(3,2); \draw[zop] (0,0)--(1,0); \draw[zop] (3,3)--(3,4); \draw[zop] (3,2)--(3,3); \draw[zop] (2,3)--(2,4); \tileanch\end{tikzpicture} & \begin{tabular}[c]{@{}l@{}}$f=1+x+y$\\ $g=1+xy+x^3y^3$\end{tabular} & $7\times7$ & $7;\ 4,4$ & $[[98r^2,12,4r]]$\\[1pt]
\begin{tikzpicture}[tilepic=0.3]\tilebox{4} \draw[xop] (0,0)--(1,0); \draw[xop] (0,1)--(1,1); \draw[xop] (1,3)--(2,3); \draw[xop] (0,1)--(0,2); \draw[xop] (0,3)--(0,4); \draw[xop] (2,0)--(2,1); \tileanch\end{tikzpicture}\;\begin{tikzpicture}[tilepic=0.3]\tilebox{4} \draw[zop] (3,2)--(4,2); \draw[zop] (3,0)--(4,0); \draw[zop] (1,3)--(2,3); \draw[zop] (3,3)--(3,4); \draw[zop] (3,2)--(3,3); \draw[zop] (2,0)--(2,1); \tileanch\end{tikzpicture} & \begin{tabular}[c]{@{}l@{}}$f=1+y+xy^3$\\ $g=y+x^2+y^3$\end{tabular} & $7\times7$ & $7;\ 4,5$ & $[[98r^2,12,4r]]$\\[1pt]
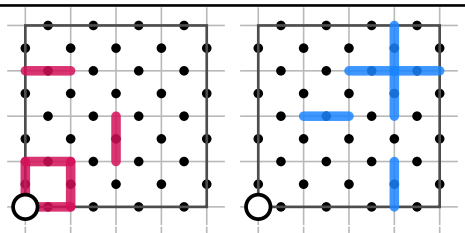
\begin{tikzpicture}[tilepic=0.3]\tilebox{4} \draw[xop] (0,0)--(1,0); \draw[xop] (0,1)--(1,1); \draw[xop] (0,3)--(1,3); \draw[xop] (0,0)--(0,1); \draw[xop] (1,0)--(1,1); \draw[xop] (2,1)--(2,2); \tileanch\end{tikzpicture}\;\begin{tikzpicture}[tilepic=0.3]\tilebox{4} \draw[zop] (3,3)--(4,3); \draw[zop] (2,3)--(3,3); \draw[zop] (1,2)--(2,2); \draw[zop] (3,3)--(3,4); \draw[zop] (3,2)--(3,3); \draw[zop] (3,0)--(3,1); \tileanch\end{tikzpicture} & \begin{tabular}[c]{@{}l@{}}$f=1+y+y^3$\\ $g=1+x+x^2y$\end{tabular} & $7\times7$ & $7;\ 4,6$ & $[[98r^2,12,4r]]$\\[1pt]
\begin{tikzpicture}[tilepic=0.3]\tilebox{4} \draw[xop] (0,0)--(1,0); \draw[xop] (0,1)--(1,1); \draw[xop] (0,3)--(1,3); \draw[xop] (0,0)--(0,1); \draw[xop] (1,0)--(1,1); \draw[xop] (3,0)--(3,1); \tileanch\end{tikzpicture}\;\begin{tikzpicture}[tilepic=0.3]\tilebox{4} \draw[zop] (3,3)--(4,3); \draw[zop] (2,3)--(3,3); \draw[zop] (0,3)--(1,3); \draw[zop] (3,3)--(3,4); \draw[zop] (3,2)--(3,3); \draw[zop] (3,0)--(3,1); \tileanch\end{tikzpicture} & \begin{tabular}[c]{@{}l@{}}$f=1+y+y^3$\\ $g=1+x+x^3$\end{tabular} & $7\times7$ & $7;\ 4,4$ & $[[98r^2,18,4r]]$\\[1pt]
\begin{tikzpicture}[tilepic=0.3]\tilebox{4} \draw[xop] (0,0)--(1,0); \draw[xop] (0,1)--(1,1); \draw[xop] (3,0)--(4,0); \draw[xop] (0,0)--(0,1); \draw[xop] (3,0)--(3,1); \draw[xop] (3,2)--(3,3); \tileanch\end{tikzpicture}\;\begin{tikzpicture}[tilepic=0.3]\tilebox{4} \draw[zop] (3,3)--(4,3); \draw[zop] (0,3)--(1,3); \draw[zop] (0,1)--(1,1); \draw[zop] (3,3)--(3,4); \draw[zop] (3,2)--(3,3); \draw[zop] (0,3)--(0,4); \tileanch\end{tikzpicture} & \begin{tabular}[c]{@{}l@{}}$f=1+y+x^3$\\ $g=1+x^3+x^3y^2$\end{tabular} & $9\times3$ & $9;\ 7,4$ & $[[162r^2,12,4r]]$\\[1pt]
\begin{tikzpicture}[tilepic=0.3]\tilebox{4} \draw[xop] (0,0)--(1,0); \draw[xop] (0,2)--(1,2); \draw[xop] (3,1)--(4,1); \draw[xop] (0,1)--(0,2); \draw[xop] (3,0)--(3,1); \draw[xop] (3,2)--(3,3); \tileanch\end{tikzpicture}\;\begin{tikzpicture}[tilepic=0.3]\tilebox{4} \draw[zop] (3,2)--(4,2); \draw[zop] (0,3)--(1,3); \draw[zop] (0,1)--(1,1); \draw[zop] (3,3)--(3,4); \draw[zop] (3,1)--(3,2); \draw[zop] (0,2)--(0,3); \tileanch\end{tikzpicture} & \begin{tabular}[c]{@{}l@{}}$f=1+y^2+x^3y$\\ $g=y+x^3+x^3y^2$\end{tabular} & $6\times6$ & $12;\ 8,4$ & $[[288r^2,24,4r]]$\\[1pt]
\begin{tikzpicture}[tilepic=0.3]\tilebox{4} \draw[xop] (0,0)--(1,0); \draw[xop] (0,1)--(1,1); \draw[xop] (3,2)--(4,2); \draw[xop] (0,2)--(0,3); \draw[xop] (3,0)--(3,1); \draw[xop] (3,1)--(3,2); \tileanch\end{tikzpicture}\;\begin{tikzpicture}[tilepic=0.3]\tilebox{4} \draw[zop] (3,1)--(4,1); \draw[zop] (0,3)--(1,3); \draw[zop] (0,2)--(1,2); \draw[zop] (3,3)--(3,4); \draw[zop] (3,2)--(3,3); \draw[zop] (0,1)--(0,2); \tileanch\end{tikzpicture} & \begin{tabular}[c]{@{}l@{}}$f=1+y+x^3y^2$\\ $g=y^2+x^3+x^3y$\end{tabular} & $6\times6$ & $12;\ 12,4$ & $[[288r^2,24,4r]]$\\[1pt]
\hline\hline
\end{longtable}

\section{Codes for Method 2: cheating operator and feasible potential}\label{app:method2}

Table~\ref{tab:method2} lists the codes for which there is a cheating operator, but the transfer graph is small enough
to find a feasible potential.

For the first code in Table~\ref{tab:method2} ($f=1+x+y$, $g=x^2+y^2+x^2y^2$), the lower bound $6r$ is not tight in
general.  It has a weight-$6$ logical operator on the $6\times6$ torus, but no operator of weight $6$ moving an anyon
pattern by $x^{6a}y^{6b}$ in the infinite plane, so these operators do not stitch together to logical operators on larger tori.  Numerically, the
lightest logical operator we found on the $12\times12$ torus has weight $16$. The reason is the folding step: on the folded $6\times6r$ torus, the bound is attained, since stacking $r$ copies of a weight-$6$ logical operator with $\Phi_{\mathrm h}\neq0$ gives a logical operator of weight $6r$. Such an operator is, however, not the image of an operator of the same weight on the $6r\times6r$ torus, so the bound obtained after folding does not carry over as an equality.  The second code is the one used in the main text; here the
diagonal operator in Eq.~\eqref{eq:cA-upper} shows that $d=6r$. For the third code, $f+g=y(1+x^2)$, so the operator consisting of one horizontal and one vertical qubit, translated by $x^{2k}$ for $k=0,\dots,3r-1$, is a logical operator of weight $6r$; hence $d=6r$ as well.

\begin{longtable}{cccc c}
\caption{Codes for which Method~2 works: on the perfect $6\times6$ torus there is a cheating operator (cheapest path of length $6$ in the transfer graph has weight $\beta<6$ in at least one direction), but the width-$6$ transfer graph ($3840$ vertices) admits a feasible potential $\psi$ in both directions, so $d\ge 6r$ on the $6r\times6r$ torus. The distance of the $6\times6$ torus is $6$.}\label{tab:method2}\\
\hline\hline
Tiles ($X$, $Z$) & $f$, $g$ & $\ell_*\times m_*$ & $\beta_{\mathrm h},\beta_{\mathrm v}$ & $[[n,k,d]]$\\
\hline
\endfirsthead
\hline\hline
Tiles ($X$, $Z$) & $f$, $g$ & $\ell_*\times m_*$ & $\beta_{\mathrm h},\beta_{\mathrm v}$ & $[[n,k,d]]$\\
\hline
\endhead
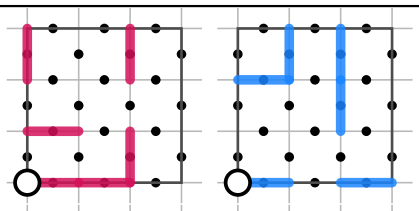
\begin{tikzpicture}[tilepic=0.34]\tilebox{3} \draw[xop] (0,0)--(1,0); \draw[xop] (0,1)--(1,1); \draw[xop] (1,0)--(2,0); \draw[xop] (0,2)--(0,3); \draw[xop] (2,0)--(2,1); \draw[xop] (2,2)--(2,3); \tileanch\end{tikzpicture}\;\begin{tikzpicture}[tilepic=0.34]\tilebox{3} \draw[zop] (2,0)--(3,0); \draw[zop] (0,2)--(1,2); \draw[zop] (0,0)--(1,0); \draw[zop] (2,2)--(2,3); \draw[zop] (2,1)--(2,2); \draw[zop] (1,2)--(1,3); \tileanch\end{tikzpicture} & \begin{tabular}[c]{@{}l@{}}$f=1+x+y$\\ $g=x^2+y^2+x^2y^2$\end{tabular} & $6\times6$ & $4,4$ & $[[72r^2,8,\ge 6r]]$\\[1pt]
\begin{tikzpicture}[tilepic=0.34]\tilebox{3} \draw[xop] (0,0)--(1,0); \draw[xop] (0,1)--(1,1); \draw[xop] (1,0)--(2,0); \draw[xop] (0,1)--(0,2); \draw[xop] (1,0)--(1,1); \draw[xop] (2,2)--(2,3); \tileanch\end{tikzpicture}\;\begin{tikzpicture}[tilepic=0.34]\tilebox{3} \draw[zop] (2,1)--(3,1); \draw[zop] (1,2)--(2,2); \draw[zop] (0,0)--(1,0); \draw[zop] (2,2)--(2,3); \draw[zop] (2,1)--(2,2); \draw[zop] (1,2)--(1,3); \tileanch\end{tikzpicture} & \begin{tabular}[c]{@{}l@{}}$f=1+x+y$\\ $g=x+y+x^2y^2$\end{tabular} & $6\times6$ & $5,5$ & $[[72r^2,8,6r]]$\\[1pt]
\begin{tikzpicture}[tilepic=0.34]\tilebox{3} \draw[xop] (0,0)--(1,0); \draw[xop] (0,1)--(1,1); \draw[xop] (1,2)--(2,2); \draw[xop] (0,0)--(0,1); \draw[xop] (1,2)--(1,3); \draw[xop] (2,1)--(2,2); \tileanch\end{tikzpicture}\;\begin{tikzpicture}[tilepic=0.34]\tilebox{3} \draw[zop] (2,2)--(3,2); \draw[zop] (1,0)--(2,0); \draw[zop] (0,1)--(1,1); \draw[zop] (2,2)--(2,3); \draw[zop] (2,1)--(2,2); \draw[zop] (1,0)--(1,1); \tileanch\end{tikzpicture} & \begin{tabular}[c]{@{}l@{}}$f=1+y+xy^2$\\ $g=1+x^2y+xy^2$\end{tabular} & $2\times6$ & $6,5$ & $[[72r^2,8,6r]]$\\[1pt]
\begin{tikzpicture}[tilepic=0.34]\tilebox{3} \draw[xop] (0,0)--(1,0); \draw[xop] (0,1)--(1,1); \draw[xop] (1,2)--(2,2); \draw[xop] (0,2)--(0,3); \draw[xop] (1,0)--(1,1); \draw[xop] (1,1)--(1,2); \tileanch\end{tikzpicture}\;\begin{tikzpicture}[tilepic=0.34]\tilebox{3} \draw[zop] (2,0)--(3,0); \draw[zop] (1,2)--(2,2); \draw[zop] (1,1)--(2,1); \draw[zop] (2,2)--(2,3); \draw[zop] (2,1)--(2,2); \draw[zop] (1,0)--(1,1); \tileanch\end{tikzpicture} & \begin{tabular}[c]{@{}l@{}}$f=1+y+xy^2$\\ $g=x+xy+y^2$\end{tabular} & $2\times6$ & $6,5$ & $[[72r^2,8,6r]]$\\[1pt]
\hline\hline
\end{longtable}

\section{Codes for Method 3: folding}\label{app:method3}

Table~\ref{tab:method3} lists the codes for which the transfer graph is too large, but the folding trick used for the
gross code gives the distance.

\begin{longtable}{ccc c}
\caption{Codes for which Method~3 works: the transfer graph of width $N$ is too large, but folding with $x^{N/2}$ and the width-$N/2$ transfer graph ($2^{18}$ states, feasible potential with $\psi\in[-6,0]$), together with the branching search for the operators that collapse, give the distance.}\label{tab:method3}\\
\hline\hline
Tiles ($X$, $Z$) & $f$, $g$ & $\ell_*\times m_*$ & $[[n,k,d]]$\\
\hline
\endfirsthead
\hline\hline
Tiles ($X$, $Z$) & $f$, $g$ & $\ell_*\times m_*$ & $[[n,k,d]]$\\
\hline
\endhead
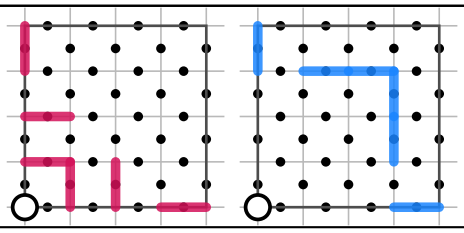
\begin{tikzpicture}[tilepic=0.3]\tilebox{4} \draw[xop] (3,0)--(4,0); \draw[xop] (0,1)--(1,1); \draw[xop] (0,2)--(1,2); \draw[xop] (0,3)--(0,4); \draw[xop] (1,0)--(1,1); \draw[xop] (2,0)--(2,1); \tileanch\end{tikzpicture}\;\begin{tikzpicture}[tilepic=0.3]\tilebox{4} \draw[zop] (3,0)--(4,0); \draw[zop] (2,3)--(3,3); \draw[zop] (1,3)--(2,3); \draw[zop] (0,3)--(0,4); \draw[zop] (3,2)--(3,3); \draw[zop] (3,1)--(3,2); \tileanch\end{tikzpicture} & \begin{tabular}[c]{@{}l@{}}$f=y+y^2+x^3$\\ $g=x+x^2+y^3$\end{tabular} & $12\times12$ & $[[288r^2,16,12r]]$\\[1pt]
\hline\hline
\end{longtable}

\end{document}